\documentclass[twocolumn,showpacs,floatfix,superscriptaddress,amsmath,amssymb,aps,10pt,prx]{revtex4-2}

\usepackage{graphicx}  % needed for figures
\usepackage{bm}        % for math
\usepackage{amssymb}   % for math
\usepackage{xspace}
\usepackage{verbatim}
\usepackage{color}
\usepackage{soul}
\usepackage{subfigure}
\usepackage[export]{adjustbox}
\usepackage{dcolumn}% Align table columns on decimal point
\usepackage{amsthm,stmaryrd,mathtools}
\usepackage{txfonts}
\usepackage{braket}
\usepackage{amsmath}
\usepackage{xcolor}
\usepackage{array}
\usepackage{multirow}
\usepackage{tabularx}
\usepackage{booktabs}
\usepackage{lipsum}
\usepackage[normalem]{ulem}
\usepackage[colorlinks=true,linkcolor=blue,citecolor=blue,urlcolor=blue]{hyperref}
\usepackage[figure,figure*]{hypcap}
\usepackage{balance} 
\usepackage{pdfpages} % include pdfs
\usepackage{pgffor} % for loops

\makeatletter
\AtBeginDocument{\let\LS@rot\@undefined}
\makeatother

\def\supplementfilename{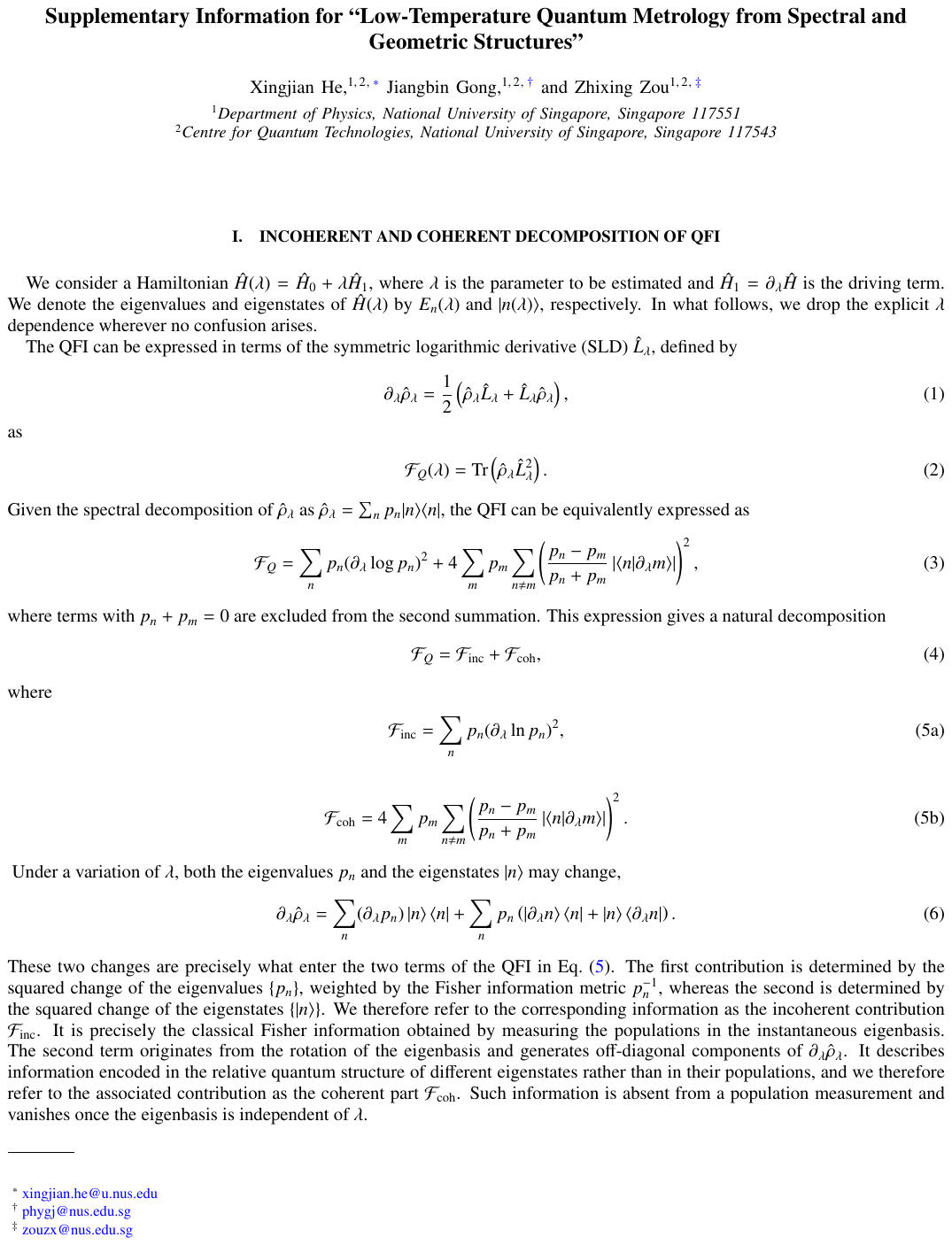}

\pdfximage{\supplementfilename}
\def\numbersupplementpages{\the\pdflastximagepages}

\newif\ifarXiv
\arXivtrue 
\newcommand{\singapore}{Department of Physics, National University of Singapore, Singapore 117551}
\newcommand{\CQT}{Centre for Quantum Technologies, National University of Singapore, Singapore 117543}

\begin{document}

\preprint{APS/123-QED}
\title{Low-Temperature Quantum Metrology from Spectral and Geometric Structures}
% Low-Temperature Quantum Metrology from Spectral and Geometric Scaling
% Thermal Metrology  at low temperatures
\author{Xingjian He}
\email{xingjian.he@u.nus.edu}
\affiliation{\singapore}
\affiliation{\CQT}

\author{Jiangbin Gong}
\email{phygj@nus.edu.sg}
\affiliation{\singapore}
\affiliation{\CQT}

\author{Zhixing Zou}
\email{zouzx@nus.edu.sg}
\affiliation{\singapore}
\affiliation{\CQT}

\begin{abstract}
    Finite-temperature quantum sensing extends metrology beyond idealized isolated settings. Here, we develop a systematic approach for identifying the low-temperature sensitivity using thermal probes and uncover qualitatively distinct scaling laws in systems with different spectra. For a discrete spectrum, a parameter-dependent excitation gap generically enhances sensitivity upon heating from zero temperature. For a gapped continuum, the associated quantum Fisher information (QFI) acquires an additional algebraic correction from thermally collective excitation near the continuum edge. For a gapless continuum, we provide criteria for low-energy QFI convergence and determine its temperature scaling. Near continuous phase transitions, the low-energy scaling can be further bridged to critical exponents and spatial dimension. We illustrate our theory on lattice systems and show that the divergent sensitivity afforded by thermal probes in the low-temperature regime (including zero temperature) is determined by the low-energy excitations instead of gap closing or quantum criticality therein. Furthermore, we construct a measurement hierarchy that quantifies the successive recovery of accessible information. Our results establish a unified framework for describing how low-energy excitations and the measurement hierarchy determine the sensitivity of thermal probes in the low-temperature regime, and offer guidance for designing equilibrium quantum sensors.
\end{abstract}

\maketitle
\section{Introduction}

Quantum metrology aims to enhance the precision of parameter estimation by exploiting quantum properties of physical probes, with a central goal of achieving favorable scaling with physical resources beyond classical limits~\cite{Giovannetti2004, Giovannetti2006, Pezze2018}. Entanglement~\cite{Huelga1997, Daryanoosh2018, Huang2024}, quantum criticality~\cite{Zanardi2007,Zanardi2008,Albuquerque2010,Rams2018,Chu2021,He2023,Montenegro2025,He2026}, and dynamically generated many-body correlations~\cite{Kitagawa1993,Helmut2014,Pang2017} provide important routes toward such enhancement. In real many-body systems (e.g., lattice systems), however, preparing and maintaining highly controlled quantum states can be extremely challenging because of unavoidable coupling to the environment~\cite{Escher2011,Demkowicz2012}. Thermal states, by contrast, arise naturally through relaxation and can often be prepared and stabilized without elaborate coherent control. This raises the possibility of using thermalization itself as a state-preparation mechanism and motivates understanding how much metrological information, quantified by the quantum Fisher information (QFI), can be encoded in equilibrium states~\cite{Invernizzi2008,Marzolino2013,Troiani2018,Sone2019,Mehboudi2019,Mihailescu_2024,Abiuso2025}.

A common intuition is that thermal mixing reduces the distinguishability between two parameter-dependent states and therefore degrades sensitivity. In line with this expectation, the equilibrium sensitivity is shown to be upper-bounded by the inverse of the squared temperature $T^{-2}$, with a prefactor determined by the parameter-encoding term~\cite{Garcia-Pintos2024,Abiuso2025,Cao2026,Pedroni2026,Zhang2026}. This bound, however, constrains only the maximum attainable information and does not determine the actual temperature dependence for a given Hamiltonian. Finite-temperature enhancement has indeed been reported in certain critical metrology protocols, where thermally populated excited states exhibit a stronger parameter response~\cite{Ostermann2024}. Analogous non-monotonic behavior also appears in quantum thermometry with gapped spectra, where thermal fluctuations can generate an optimal finite temperature for sensitivity~\cite{Correa2015,Campbell_2018,potts2019fundamental,mok2021optimal,aiache2026,Yuan2026}. These results indicate that the effect of temperature on sensitivity is not always destructive and depends strongly on the probe’s microscopic properties, motivating a systematic study to describe the underlying mechanisms.

This issue becomes particularly subtle in lattice systems, where the low-energy spectrum can change qualitatively with system size. For a finite system at sufficiently low temperature, only a few discrete excitations are thermally accessible, and thus the sensitivity is often characterized in terms of the few lowest eigenstates. As the system size increases, however, the levels within the thermal energy window become increasingly dense and eventually form a continuum. In this regime, a few discrete excitations become insufficient to describe the low-temperature QFI, given that the density and parameter dependence of low-lying states near the continuum edge can qualitatively modify the temperature dependence of the sensitivity. The interplay between the thermal energy window and the low-energy spectral structure therefore plays a fundamental role in determining the equilibrium metrological response of thermal probes.

In this work, we investigate how the low-energy properties determine the temperature dependence and size scaling of the sensitivity of thermal equilibrium states.  A parameter variation generally enters both the energy spectrum and the corresponding eigenstates, which represent two distinct microscopic origins of sensitivity. Accordingly, a decomposition of QFI into population and eigenstate contributions arises~\cite{Braunstein1994,Zanardi2007,Paris2009,Liu2014,Liu2020}, enabling a unified analysis of the roles of spectral response and eigenstate geometry. This decomposition reveals three physically distinct channels: the first-order parameter dependence of excitation energies, the ground-state sensitivity widely studied in quantum critical metrology, and the geometric response of thermally populated excited states. It thus extends mechanisms for quantum metrology beyond the conventional ground-state perspective.

Within our framework, we establish a classification of low-temperature equilibrium sensitivity based on the structure of the low-energy spectrum. For a discrete spectrum, a parameter-dependent gap above the ground state generically increases the QFI upon heating from zero temperature. For a gapped continuum, the density of states and geometric properties near the continuum edge introduce an algebraic correction. The leading thermal correction hence arises from the competition among population sensitivity, ground-state geometry, and the geometric response of thermally populated excited states, so that enhancement is no longer universal but depends on the dominant contribution. We also notice that a divergent QFI is possible in the presence of a nonzero gap and temperature. The low-temperature behavior becomes considerably richer in a gapless continuum. In the thermodynamic limit, the low-temperature QFI can remain finite, diverge logarithmically or algebraically as $T\to0$, depending on the low-energy dispersion, its parameter dependence, and the eigenstate geometry. In the case of finite QFI, the dominant low-temperature correction determines whether heating enhances the sensitivity. Taken together, our results in gapped and gapless phases clarify that criticality or gap closing alone does not guarantee divergent sensitivity at low temperatures. Instead, the complete picture requires focusing on both the low-energy spectral and geometric scaling properties. At quantum phase transitions, we further relate these low-energy scaling laws to the critical exponents and spatial dimension. Beyond sensitivity itself, we apply a measurement hierarchical analysis to quantify how fast the recovery back to the total QFI occurs. Together, our results provide a Hamiltonian-based approach for characterizing both equilibrium sensitivity and the feasibility and complexity of its extraction.

\section{Results}
\subsection{Quantum Fisher information and its coherent and incoherent decomposition} \label{sec:qfi_decomposition}

We consider estimation of the parameter $\lambda$ encoded in the Hamiltonian $\hat H(\lambda)=\hat H_0+\lambda\hat H_1$. The sensitivity is quantified by the QFI, which sets the ultimate estimation precision through the quantum Cramér–Rao bound $\delta\lambda^2\ge \mathcal{F}_Q^{-1}$~\cite{Braunstein1994,Paris2009}. For a general parameter-dependent state $\hat{\rho}_\lambda$, variation in $\lambda$ enters both the eigenvalues and eigenstates of the probe state $\hat\rho_\lambda$~\cite{Troiani2018}, leading to the decomposition of $\mathcal{F}_Q$ as
\begin{equation}
    \mathcal F_Q=\mathcal F_{\mathrm{inc}}+\mathcal F_{\mathrm{coh}}.
\end{equation}
The physical interpretation of this decomposition follows directly from the spectral representation of the state. The incoherent contribution $\mathcal F_{\mathrm{inc}}$ captures information encoded in population and equals the classical Fisher information obtained through measurements in the eigenbasis. The coherent contribution $\mathcal F_{\mathrm{coh}}$ arises from inter-coupling between pairwise eigenstates due to nonzero off-diagonal elements of $\partial_\lambda\hat{\rho}_\lambda$, in the unperturbed eigenbasis. This decomposition separates the roles of population response and eigenstate geometry in determining sensitivity. For formal definitions and expressions, please see Supplementary Information (SI).

\subsection{Low-temperature sensitivity across different spectral structures} \label{sec:low_temperature}

We now specialize the above decomposition to the case when the probe state $\hat \rho_\lambda$ is a Gibbs ensemble at a given temperature $T$,
\begin{equation}
\hat{\rho}_\lambda=\frac{e^{-\beta \hat{H}(\lambda)}}{Z}=\sum_n p_n\ket{n}\bra{n}, \qquad p_n=\frac{e^{-\beta E_n}}{Z},
\end{equation} where $\beta=(k_BT)^{-1}$ and $Z=\sum_n e^{-\beta E_n}$ with fixed $k_B=1$ throughout the paper. Since the Gibbs weight $p_n$ is invariant under a constant shift of all energy levels, it is convenient to take the ground-state energy as the reference and introduce the excitation energy gaps, $\Delta_n:=E_n-E_0$. The Gibbs weights then satisfy
\begin{equation}
    \begin{split}
        \partial_\lambda p_n &= -\beta p_n \left( \partial_\lambda \Delta_n - \sum_m p_m\partial_\lambda \Delta_m \right),\\
        \frac{\left(p_n-p_m\right)}{\left(p_n+p_m\right)} &= -\tanh\left[\beta(\Delta_n-\Delta_m)/2\right]. 
    \end{split}
    \label{eq:Gibbs_relation}
\end{equation}

To compare systems with different sizes and spectral structures on the same footing, we consider the QFI density throughout this work
\begin{equation}
    \mathcal{Q} \equiv \frac{\mathcal{F}_Q}{V} =
    \mathcal{Q}_{\mathrm{inc}} + \mathcal{Q}_{\mathrm{coh}},
    \label{eq:QFI_density}
\end{equation}
where $V$ denotes the system size. Substituting Eq.~\eqref{eq:Gibbs_relation} into the mixed-state QFI~\cite{Liu2014} yields the two contributions
\begin{subequations}
\begin{equation}
    \mathcal{Q}_{\mathrm{inc}} = \frac{\beta^2}{V}
    \sum_n p_n  \left( \partial_\lambda\Delta_n - \sum_m p_m\partial_\lambda\Delta_m \right)^2,
    \label{eq:Qinc_discrete}
\end{equation}
\begin{equation}
    \mathcal{Q}_{\mathrm{coh}} = \sum_m p_m\,\mathcal{G}_m=\frac{4}{V}\sum_mp_m \sum_{n\neq m} \tanh^2 \left[ \frac{\beta(\Delta_n-\Delta_m)}{2} \right] g_{nm}.
    \label{eq:Qcoh_discrete}
\end{equation}
\label{eq:Gibbs_QFI_density}
\end{subequations}
where the quantum geometry element is $g_{nm}=|\braket{n|\partial_\lambda m}|^2$. Eq.~\eqref{eq:Gibbs_QFI_density} provides a transparent interpretation of the two contributions. The incoherent part $\mathcal{Q}_\mathrm{inc}$ is the thermal variance of the level responses $\partial_\lambda\Delta_n$, and therefore measures how differently the thermally populated levels shift with the parameter to the first order. The coherent part $\mathcal{Q}_\mathrm{coh}$ is the thermal average of the geometric response density $\mathcal{G}_m$. In particular, $g_{nm}$ accounts for the coupling between the pairwise eigenstates under the parameter variation, while the hyperbolic thermal factor in Eq.~\eqref{eq:Qcoh_discrete} suppresses coherent channels whose energy separation is less than the thermal energy window, i.e., $\beta|\Delta_n-\Delta_m|\ll1$. %In the zero-temperature limit for a nondegenerate ground state, $\mathcal{Q}_{\mathrm{inc}}\to0$, while $\mathcal{Q}_{\mathrm{coh}}$ reduces to the ground-state QFI density.

Due to this thermal-average structure in Eq.~\eqref{eq:Gibbs_QFI_density}, the leading-order contributions are controlled by the eigenstates lying within a thermal energy window of order $k_BT$ above the ground state. The low-temperature behavior is therefore determined not only by the temperature itself, but also by how the spectrum is organized within this window. For a finite system, only a few discrete levels may participate, and the discrete sums in Eq.~\eqref{eq:Gibbs_QFI_density} provide the natural description. As the system size scales up, however, the level spacing in the low-energy sector may become much smaller than the thermal scale, so that a large number of states contribute and a continuum description is more appropriate.

\begin{figure}
  \includegraphics[width=0.97\linewidth]{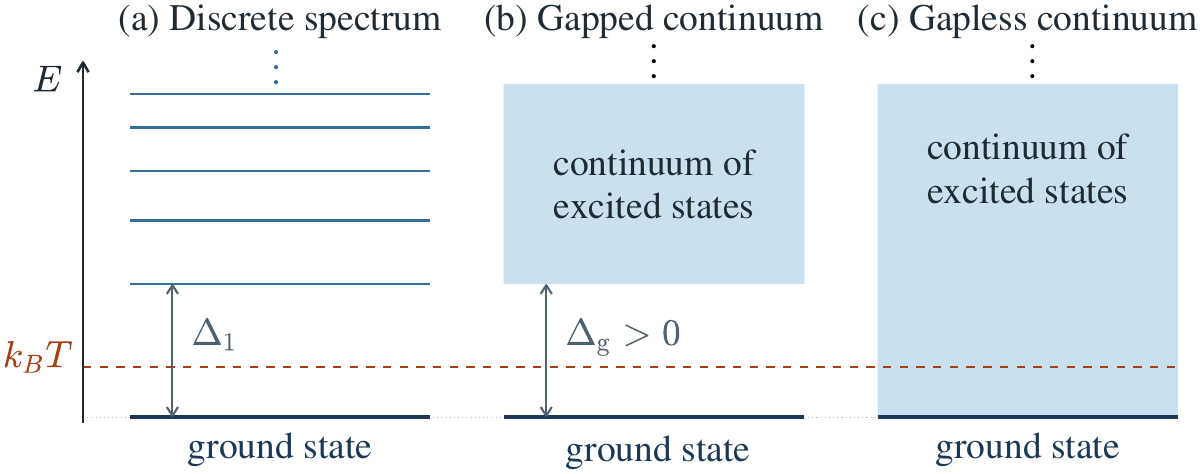}
    \caption{
    Schematic of various low-energy excitation spectra. (a) The discrete spectrum has a first excitation gap $\Delta_1=E_1-E_0$. (b) The continuum begins at a finite excitation energy $\Delta_\mathrm{g}>0$. (c) The gapless continuum contains excitations arbitrarily close to the ground state $\Delta_\mathrm{g}=0$. Blue shading denotes a continuum of excited states, whereas the dashed line indicates the thermal energy window $k_BT$.
    }
    \label{fig:Spectra}
\end{figure}

In the continuum limit, we introduce a continuous eigenstate label $\eta$ (e.g., the Bloch wavevector) such that the sum over eigenstates per unit volume becomes a continuous integral,
\begin{equation}
    \frac{1}{V} \sum_n f_n \longrightarrow \int d\eta\,f(\eta).
    \label{eq:continuum_replacement}
\end{equation}
Note that the label $\eta$ is understood as a continuous eigenstate label rather than the energy itself. This is because at the same energy, there can be different states with different $\eta$, which can in general have different parameter and geometric responses. %Equation~\eqref{eq:continuum_replacement} also makes explicit why the natural quantity in the continuum limit is the QFI density: the extensive factor associated with the increasing number of continuum states is removed by the overall normalization by $N$. %If an isolated discrete state remains separated from the continuum, its contribution must be retained separately rather than absorbed into the continuum integral.

The low-temperature behavior depends on how the thermally populated states are organized in the spectrum. This naturally leads to three qualitatively different regimes, as shown in Fig.~\ref{fig:Spectra}. When the level spacing within the thermal window remains larger than or comparable to $k_BT$, only a few low-lying excitations are thermally accessible, and the response is described in terms of discrete levels. Since the Hilbert space dimension can grow quickly with system size, the excited states may first form an effective continuum while the ground state remains separated by a finite gap as the system size enlarges. The zero-temperature response is then still determined by the isolated ground state, whereas finite-temperature corrections originate from thermally activated states near the continuum edge. If this gap eventually closes, the continuum extends down to arbitrarily low excitation energies, and the low-temperature behavior becomes controlled directly by the spectral and geometric properties near zero energy. In the following, we will discuss these three regimes separately in detail, with the main results summarized in Table~\ref{tab:thermal_qfi_summary}.

%%%%%%%%%%%%%%%%%%%%%%%%%%%%%%%%%%%%%%%%%%%%%%%%%%%%%%%%%%%%%%%%%%%%%%%%%%%%%%%%%%%%%%%%%%%

\begin{table*}[t]
\caption{
Summary of the low-temperature scaling of the QFI density for discrete, gapped-continuum, and gapless-continuum spectra. The last column gives the condition for finite-temperature enhancement upon heating from zero temperature. For continuous spectra, the enhancement criterion applies to the convergent regime $\mu>-1$, $\sigma>-1$, and $\kappa_{\mathrm{inc}}^{(\mathrm{gl})}<0$, in which all low-temperature corrections vanish as $T\to0$.
}
\label{tab:thermal_qfi_summary}

\centering
\setlength{\tabcolsep}{5pt}
\renewcommand{\arraystretch}{1.35}

\begin{ruledtabular}
\begin{tabular}{cccc}

Spectrum
&
Incoherent QFI
&
Coherent QFI
&
Low-$T$ enhancement
\\
\colrule
\noalign{\vskip 5pt}

\parbox[c]{0.17\textwidth}{
\raggedright
Discrete
}
&
$\displaystyle
\frac{\beta^2}{V}
(\partial_\lambda\Delta_1)^2
e^{-\beta\Delta_1}
$
&
$\displaystyle
\mathcal{Q}_{\mathrm{coh}}(0)
+
c_1 e^{-\beta\Delta_1}
$
&
$\displaystyle
\partial_\lambda\Delta_1\neq0
$
\\[10pt]

\parbox[c]{0.17\textwidth}{
\raggedright
Gapped continuum
}
&
$\displaystyle
A_{\mathrm{inc}}
(\partial_\lambda\Delta_\mathrm{g})^2
\beta^{\kappa_{\mathrm{inc}}^{(\mathrm{g})}}
e^{-\beta\Delta_\mathrm{g}}
$
&

$\displaystyle
\begin{cases}
    \mathcal{Q}_{\mathrm{coh}}(0)
+
e^{-\beta\Delta_\mathrm{g}}
\left(
-A_\mu\beta^{\kappa_{\mathrm{gs}}}
+
B_\sigma\beta^{\kappa_{\mathrm{ex}}}
\right),
& \mu>-1,\\[4pt]
\mathrm{requires\ an\ IR\ cutoff},
& \mu\le-1,\\[4pt]
\end{cases}
$
&
$\displaystyle
\begin{cases}
C_*>0,
&
\substack{
\kappa_{\mathrm{inc}}^{(\mathrm{g})},\
\kappa_{\mathrm{gs}},\ \kappa_{\mathrm{ex}}<0
},
\\[7pt]
\text{not applicable},
&
\text{otherwise}
\end{cases}
$
\\[10pt]

\parbox[c]{0.17\textwidth}{
\raggedright
Gapless continuum
}
&
$\displaystyle
\widetilde A_{\mathrm{inc}}
\beta^{\kappa_{\mathrm{inc}}^{(\mathrm{gl})}}
$
&
$\displaystyle
\begin{cases}
\mathcal{Q}_{\mathrm{coh}}(0)
-\widetilde A_\mu\beta^{\kappa_{\mathrm{gs}}}
+\widetilde B_\sigma\beta^{\kappa_{\mathrm{ex}}},
& \mu>-1,\\[4pt]
\ln\beta,
& \mu=-1,\\[4pt]
\beta^{-\frac{\mu+1}{\alpha}},
& -1-2\alpha<\mu<-1,\\[4pt]
\text{requires an IR cutoff},
& \mu\leq-1-2\alpha
\end{cases}
$
&
$\displaystyle
\begin{cases}
\widetilde C_*>0,
&
\substack{
\kappa_{\mathrm{inc}}^{(\mathrm{gl})},\ 
\kappa_{\mathrm{gs}},\ 
\kappa_{\mathrm{ex}}<0
},
\\[7pt]
\text{not applicable},
&
\text{otherwise}
\end{cases}
$
\\[5pt]

\end{tabular}
\end{ruledtabular}
\end{table*}

%%%%%%%%%%%%%%%%%%%%%%%%%%%%%%%%%%%%%%%%%%%%%%%%%%%%%%%%%%%%%%%%%%%%%%%%%%%%%%%%%%%%%%%%%%%

\subsubsection{Discrete spectrum}

We first consider a finite system with a discrete spectrum and a nondegenerate ground state. At sufficiently low temperature, the Gibbs weight is dominated by the ground state and the first excited state. Denoting the first excitation gap by $\Delta_1$, the Gibbs weights can be approximated as $p_0\simeq1-e^{-\beta\Delta_1}$ and $p_1\simeq e^{-\beta\Delta_1}$. For the incoherent contribution, we can apply the two-level approximation directly to Eq.~\eqref{eq:Qinc_discrete}, yielding $\mathcal{Q}_{\mathrm{inc}} \simeq \frac{\beta^2(\partial_\lambda\Delta_1)^2}{4V\cosh^2(\beta\Delta_1/2)}$. 
In the strict low-temperature limit $\beta\Delta_1\gg1$, this further simplifies to
\begin{equation}
    \mathcal{Q}_{\mathrm{inc}} \simeq \frac{\beta^2(\partial_\lambda\Delta_1)^2}{V} e^{-\beta\Delta_1}.
    \label{eq:Qinc_lowT}
\end{equation}

For the coherent contribution, the zero-temperature value is given by
$\mathcal{Q}_{\mathrm{coh}}(0) = \frac{4}{V}\sum_{n>0}g_{0n}$, which is precisely the QFI density of the nondegenerate ground state~\cite{Provost1980,You2007,Zanardi2007FS,Ma2010}. Unlike the incoherent contribution, this value involves the geometric coupling between the ground state and all the excited states. Therefore, even if only the two lowest states are appreciably populated, $\mathcal{Q}_\mathrm{coh}(0)$ cannot in general be expressed using a two-level system. Nevertheless, at low temperature the Gibbs weights themselves can still be truncated, whereas the full geometric response densities $\mathcal{G}_0$ and $\mathcal{G}_1$ are retained. Substituting into Eq.~\eqref{eq:Qcoh_discrete} and expanding to leading order in $e^{-\beta\Delta_1}$ gives
\begin{equation}
    \mathcal{Q}_{\mathrm{coh}}(T) - \mathcal{Q}_{\mathrm{coh}}(0) \simeq c_1 e^{-\beta\Delta_1},
    \label{eq:Qcoh_lowT}
\end{equation}
where
\begin{equation}
    c_1 =  \frac{4}{V} \sum_{n>1} \left(g_{1n}-g_{0n}\right) - \frac{16}{V}g_{01}.
    \label{eq:c1}
\end{equation}
The first term of Eq.~\eqref{eq:c1} describes the change in the geometric response density induced by thermally populating the first excited state, whereas the second term arises from the thermal suppression of the coherent channel between the ground and first excited states.

Combining the two contributions, deep in the low-temperature regime, the total QFI density can be written as
\begin{equation}
    \mathcal{Q}(T)-\mathcal{Q}(0) \simeq e^{-\beta\Delta_1} \left[\frac{\beta^2(\partial_\lambda\Delta_1)^2}{V} + c_1\right].
    \label{eq:Q_discrete_asymptotic}
\end{equation}
where $\mathcal{Q}(0)=\mathcal{Q}_{\mathrm{coh}}(0)$ due to the vanishing $\mathcal{Q}_{\mathrm{inc}}(0)$. Eq.~\eqref{eq:Q_discrete_asymptotic} directly determines the slope of the QFI vs temperature in the low-temperature regime. Indeed, differentiating this expression with respect to $\beta$, we obtain
\begin{equation}
    \partial_\beta\mathcal{Q}\simeq e^{-\beta\Delta_1}\left[\frac{2\beta(\partial_\lambda\Delta_1)^2}{V} - \Delta_1\left(\frac{\beta^2(\partial_\lambda\Delta_1)^2}{V}+ c_1 \right) \right].
    \label{eq:Q_lowT_derivative}
\end{equation}
For the generic case $\partial_\lambda\Delta_1\neq0$, the term proportional to $\beta^2$ dominates as $\beta\to\infty$, such that $\partial_\beta\mathcal{Q}<0$. Since $\beta$ decreases with increasing temperature, the QFI density therefore initially increases as the system is heated away from zero temperature, which has also been observed in several case-by-case studies~\cite{Mehboudi2016,Ostermann2024}. Note that this low-temperature enhancement is independent of the sign of $c_1$; however, $c_1$ modifies both the magnitude of the enhancement and the temperature range over which it persists: a positive $c_1$ increases the maximal enhancement and shifts the enhanced-sensitivity region toward higher temperatures, whereas a negative $c_1$ gives the opposite effect. 

\subsubsection{Gapped continuum with an isolated ground state}

We next consider a spectrum with a nondegenerate isolated ground state separated from a continuum of excitations by a finite gap $\Delta_\mathrm{g}$. In contrast to the discrete case, where the low-temperature correction is dominated by a single first-excited level, here all the states within a thermal energy window of order $k_BT$ above the continuum edge may contribute. We keep the isolated ground state separately and label the excited continuum by $\eta>0$, with $\lim_{\eta\to0^+}\Delta(\eta)=\Delta_\mathrm{g}$. Near the continuum edge, we assume the algebraic scaling forms
\begin{equation}
    \Delta(\eta)-\Delta_\mathrm{g}\sim a\eta^\alpha, \qquad \partial_\lambda[\Delta(\eta)-\Delta_\mathrm{g}]\sim b\eta^\gamma,
    \label{eq:gapped_continuum_scaling}
\end{equation}
where $\alpha>0$ and $\gamma\geq0$. Such algebraic forms dictate that the dispersion and its parameter response are convergent for low-energy states. At low temperature, the Boltzmann factor takes the form $e^{-\beta\Delta(\eta)}\sim e^{-\beta\Delta_\mathrm{g}}e^{-\beta a\eta^\alpha}$, so that the population of the continuum is still exponentially suppressed by the finite gap, while the thermally accessible excited states are confined to a narrow region near the continuum edge, i.e., $\eta\lesssim\eta_T\sim\beta^{-1/\alpha}$. Thus, the finite gap determines the overall exponential activation of the excited continuum, and the exponent $\alpha$ controls the number of low-energy continuum modes near the edge that fall within the thermal window.

For the incoherent contribution, the leading low-temperature correction comes from the weakly populated continuum. Using Eq.~\eqref{eq:continuum_replacement}, we obtain
\begin{equation}
    \mathcal{Q}_{\mathrm{inc}} \simeq \beta^2 \int d\eta\, e^{-\beta\Delta(\eta)}
    \left[\partial_\lambda\Delta(\eta)\right]^2.
    \label{eq:Qinc_gapped_integral}
\end{equation}
For the generic case $\partial_\lambda\Delta_\mathrm{g}\neq0$, the level response approaches $\partial_\lambda\Delta(\eta)\simeq\partial_\lambda\Delta_\mathrm{g}$ near the continuum edge, which gives
\begin{equation}
    \mathcal{Q}_{\mathrm{inc}} \sim A_{\mathrm{inc}} \left(\partial_\lambda\Delta_\mathrm{g}\right)^2 \beta^{2-\frac{1}{\alpha}} e^{-\beta\Delta_\mathrm{g}},
    \label{eq:Qinc_gapped_continuum}
\end{equation}
where $A_{\mathrm{inc}}\sim a^{-\frac{1}{\alpha}}\Gamma\left(1+\frac{1}{\alpha}\right)>0$ collects the contribution from the continuum edge. Compared with the discrete case, the incoherent contribution is still exponentially suppressed by $e^{-\beta\Delta_\mathrm{g}}$, but with the additional algebraic factor $\beta^{-1/\alpha}$ that arises from the continuous set of thermally accessible states near the excitation edge. The gap therefore determines the energetic cost of thermal activation, whereas $\alpha$ controls the effective number of continuum modes lying within the thermal window near the excitation edge.

For the coherent contribution, the zero-temperature value remains the QFI density of the isolated ground state, $\mathcal{Q}_{\mathrm{coh}}(0)=4\int d\eta\,g_{0\eta}$. As in the discrete case, this quantity involves the geometric coupling between the ground state and the entire excited continuum, so the coherent response cannot in general be reduced to the thermally populated low-energy states alone. Near the continuum edge, we assume
\begin{equation}
    g_{0\eta} = \left|\braket{0|\partial_\lambda\eta}\right|^2 \sim \eta^\mu.
    \label{eq:g0eta_gapped}
\end{equation}
For $\mu>-1$, the zero-temperature QFI is finite, and we may characterize the geometric response carried by the excited continuum through
\begin{equation}
    \mathcal{G}_\eta(T)-\mathcal{G}_0(T) \sim B\,\eta^\sigma \Phi_\sigma\!\left(\beta a\eta^\alpha\right), \qquad \sigma>-1,
    \label{eq:Geta_gapped}
\end{equation}
where $\Phi_\sigma(x)$ is a convergent function for $x=O(1)$ and $B$ can have either sign. Near the continuum edge, the only low-energy scale is $\Delta(\eta)-\Delta_\mathrm{g}\sim a\eta^\alpha$, so finite-temperature effects naturally enter through the dimensionless variable $\beta a\eta^\alpha$. The factor $\eta^\sigma$ characterizes the scaling near the continuum edge, while $\Phi_\sigma$ describes the finite-temperature crossover. The conditions $\mu>-1$ and $\sigma>-1$ ensure infrared convergence of the ground- and excited-state coherent response, respectively. Within this infrared-convergent regime, substituting the edge scalings in Eqs.~\eqref{eq:g0eta_gapped} and \eqref{eq:Geta_gapped} into the continuum form of Eq.~\eqref{eq:Qcoh_discrete}, plus further using Eq.~\eqref{eq:continuum_replacement} we arrive at
\begin{equation}
    \mathcal{Q}_{\mathrm{coh}}(T) - \mathcal{Q}_{\mathrm{coh}}(0)  \sim e^{-\beta\Delta_\mathrm{g}} \left[  -A_\mu\beta^{-\frac{\mu+1}{\alpha}} + B_\sigma\beta^{-\frac{\sigma+1}{\alpha}} \right],
    \label{eq:Qcoh_gapped_continuum}
\end{equation}
where $A_\mu\sim\frac{1}{\alpha}a^{-\frac{\mu+1}{\alpha}}\Gamma\left(\frac{\mu+1}{\alpha}\right)>0$ is a temperature-independent coefficient, while $B_\sigma\sim\frac{B}{\alpha}a^{-\frac{\sigma+1}{\alpha}}\int dx\,x^{\frac{\sigma+1}{\alpha}-1}e^{-x}\Phi_\sigma(x)$ can have either sign. The first term in Eq.~\eqref{eq:Qcoh_gapped_continuum} describes the thermal suppression of the ground-to-continuum coherent channels already present at zero temperature, whereas the second term originates from the geometric response carried by the thermally populated continuum states. Their competition is the continuous counterpart of the coefficient $c_1$ in the discrete case.

Combining the incoherent and coherent contributions, the total QFI density in the gapped-continuum regime takes the asymptotic form
\begin{equation}
\begin{split}
    \mathcal{Q}(T)-\mathcal{Q}(0) \sim e^{-\beta\Delta_\mathrm{g}} \left[ A_{\mathrm{inc}}(\partial_\lambda\Delta_\mathrm{g})^2 \beta^{\kappa_{\mathrm{inc}}^{(\mathrm{g})}}  - A_\mu \beta^{\kappa_{\mathrm{gs}}} + B_\sigma \beta^{\kappa_{\mathrm{ex}}} \right],
    \label{eq:Q_gapped_continuum}
\end{split} 
\end{equation}
where
\begin{equation}
    \kappa_{\mathrm{inc}}^{(\mathrm{g})} = 2-\frac{1}{\alpha}, \qquad \kappa_{\mathrm{gs}} = -\frac{\mu+1}{\alpha}, \qquad \kappa_{\mathrm{ex}} = -\frac{\sigma+1}{\alpha}.
    \label{eq:gapped_exponents}
\end{equation}
All three contributions share the same activated factor $e^{-\beta\Delta_\mathrm{g}}$, reflecting the finite energy cost required to populate the continuum. Their relative dominance is therefore determined by the algebraic exponents in Eq.~\eqref{eq:gapped_exponents}. Differentiating Eq.~\eqref{eq:Q_gapped_continuum} with respect to $\beta$, we obtain
\begin{equation}
\begin{split}
    \partial_\beta\mathcal{Q} \sim e^{-\beta\Delta_\mathrm{g}} \Bigg[ & A_{\mathrm{inc}}(\partial_\lambda\Delta_\mathrm{g})^2 \beta^{\kappa_{\mathrm{inc}}^{(\mathrm{g})}} \left(\frac{\kappa_{\mathrm{inc}}^{(\mathrm{g})}}{\beta} - \Delta_\mathrm{g} \right) - A_\mu  \beta^{\kappa_{\mathrm{gs}}}  \left( \frac{\kappa_{\mathrm{gs}}}{\beta} - \Delta_\mathrm{g}  \right) \\
    &+ B_\sigma \beta^{\kappa_{\mathrm{ex}}} \left(\frac{\kappa_{\mathrm{ex}}}{\beta} - \Delta_\mathrm{g} \right) \Bigg].
    \label{eq:Q_gapped_derivative}
\end{split}
\end{equation}
We highlight this as the key distinction between the discrete and the gapped continuum spectra cases. First, the dispersion near the continuum edge introduces an additional algebraic temperature scaling to the incoherent QFI, implying that a flat continuum may boost the incoherent sensitivity towards $\beta^2e^{-\beta\Delta_\mathrm{g}}$. Second, the way the coherent QFI approaches the zero-temperature value is instead algebraic rather than a constant in the discrete case. As $\beta\to\infty$, the contribution with the largest algebraic exponent dominates. Denoting this exponent by
\begin{equation}
    \kappa_*^{(\mathrm{g})} = \max\left\{ \kappa_{\mathrm{inc}}^{(\mathrm{g})}, \kappa_{\mathrm{gs}}, \kappa_{\mathrm{ex}}  \right\},
\end{equation}
the leading correction can be written as $\mathcal{Q}(T)-\mathcal{Q}(0) \sim C_*\beta^{\kappa_*^{(\mathrm{g})}}e^{-\beta\Delta_\mathrm{g}}$, where $C_*$ is the corresponding coefficient. Its derivative satisfies
\begin{equation}
    \partial_\beta\mathcal{Q} \sim C_*\beta^{\kappa_*^{(\mathrm{g})}}e^{-\beta\Delta_\mathrm{g}} \left(\frac{\kappa_*^{(\mathrm{g})}}{\beta} - \Delta_\mathrm{g} \right).
\end{equation}
Therefore, in the low-temperature limit, the sign of the leading variation is determined by $C_*$: a positive dominant correction $C_*>0$ gives $\partial_\beta\mathcal{Q}<0$ and hence an initial temperature-enhanced QFI density, while a negative $C_*$ deteriorates sensitivity upon heating. 

The above result reveals three distinct mechanisms controlling the low-temperature behavior. (1) If the incoherent contribution dominates, i.e., $\kappa_{\mathrm{inc}}^{(\mathrm{g})}>\kappa_{\mathrm{gs}},\kappa_{\mathrm{ex}}$, heating activates population sensitivity near the low-energy continuum edge and enhances the QFI. This is the continuous analogue of the discrete-spectrum sensitivity-enhancing mechanism, with the additional algebraic factor $\beta^{-1/\alpha}$. For a smooth continuum with $\mu,\sigma\ge0$, this contribution typically dominates asymptotically. (2) If the excited-state coherent contribution dominates, i.e., $\kappa_{\mathrm{ex}}>\kappa_{\mathrm{inc}}^{(\mathrm{g})},\kappa_{\mathrm{gs}}$, heating activates the geometric sensitivity of thermally populated continuum states, leading to enhancement when its coefficient $B_\sigma$ is positive. (3) If the ground-state coherent correction dominates, i.e., $\kappa_{\mathrm{gs}}>\kappa_{\mathrm{inc}}^{(\mathrm{g})},\kappa_{\mathrm{ex}}$, the leading effect of heating is the loss of ground-state geometric sensitivity, and the QFI decreases.

As a complement, for scaling exponent $\mu\le-1$, the integral defining $\mathcal Q_{\rm coh}(0)$ diverges at the continuum edge. Moreover, the ground-state population remains finite in this regime, so both zero- and finite-temperature QFI densities diverge despite a nonzero gap. Therefore, the finite-temperature correction in Eq.~\eqref{eq:Qcoh_gapped_continuum} is only applicable if evaluated with an infrared cutoff. At marginal value $\mu=-1$,
\begin{equation}
    \mathcal{Q}_\mathrm{coh}(0)\sim -\ln \eta_\mathrm{IR},
\end{equation}
whereas for $\mu<-1$,
\begin{equation}
    \mathcal{Q}_\mathrm{coh}(0)\sim \eta_\mathrm{IR}^{-\mu+1}.
\end{equation}
For an isotropic $d$-dimensional lattice system, the infrared cutoff is $\eta_\mathrm{IR}\sim L^{-d}$. This gives either logarithmic or algebraic divergence of QFI density with system size for $\mu\le -1$. Physically, such a divergent QFI emerges when the driving term $\hat H_1=\partial_\lambda \hat H$ contains long-range couplings or has a local unbounded spectrum. We will elaborate on this scenario using a Kitaev chain with long-range pairings in Sec.~\ref{sec:numerics}.

\subsubsection{Gapless continuum}

We finally consider the gapless regime, which, at the level of the low-energy spectrum, follows from Eq.~\eqref{eq:gapped_continuum_scaling} by taking the excitation gap to zero, $\Delta_\mathrm{g}=0$. The continuum then extends down to zero excitation energy in the thermodynamic limit, and thus the exponential activation factor $e^{-\beta\Delta_\mathrm{g}}$ disappears. The low-energy spectrum and its parameter response reduce to
\begin{equation}
    \Delta(\eta)\sim a\eta^\alpha, \qquad  \partial_\lambda\Delta(\eta)\sim b\eta^\gamma,
    \label{eq:gapless_scaling}
\end{equation}
where $\alpha>0$ and $\gamma\geq0$. The thermal energy window is determined by $\beta\Delta(\eta)\lesssim1$, giving $\eta_T\sim\beta^{-1/\alpha}$. In contrast to the gapped continuum, the low-temperature behavior is therefore controlled directly by the gapless low-energy scaling rather than by an exponential activation factor.

For the incoherent contribution, the gapless result cannot be obtained by simply setting $\Delta_\mathrm{g}=0$ in Eq.~\eqref{eq:Qinc_gapped_continuum}. When the system is in a gapless phase, the gap is pinned to zero, implying $\partial_\lambda\Delta_\mathrm{g}=0$. The leading parameter dependence is therefore determined only by the low-energy dispersion itself. Using Eq.~\eqref{eq:gapless_scaling}, we obtain
\begin{equation}
    \mathcal{Q}_{\mathrm{inc}} \sim  \beta^2 \int d\eta\, e^{-\beta\Delta(\eta)}
    \left[\partial_\lambda\Delta(\eta)\right]^2 \sim \widetilde A_{\mathrm{inc}} \beta^{\kappa_{\mathrm{inc}}^{(\mathrm{gl})}},
    \label{eq:Qinc_gapless}
\end{equation}
where
\begin{equation}
    \kappa_{\mathrm{inc}}^{(\mathrm{gl})} = 2-\frac{2\gamma+1}{\alpha},
    \label{eq:kappa_inc}
\end{equation}
and $\widetilde A_{\mathrm{inc}} \sim \frac{b^2}{\alpha} a^{-(2\gamma+1)/\alpha} \Gamma\left(\frac{2\gamma+1}{\alpha}\right)>0$. The exponent reflects the competition between the factor $\beta^2$, the shrinking thermal window $\eta_T\sim\beta^{-1/\alpha}$, and the low-energy parameter response $\partial_\lambda\Delta(\eta)\sim\eta^\gamma$. Note that the incoherent contribution $\mathcal{Q}_{\mathrm{inc}}$ now exhibits three qualitatively different low-temperature behaviors. For $\kappa_{\mathrm{inc}}^{(\mathrm{gl})}<0$, it vanishes as $T\to0$. For $\kappa_{\mathrm{inc}}^{(\mathrm{gl})}=0$, it approaches a finite constant, whereas for $\kappa_{\mathrm{inc}}^{(\mathrm{gl})}>0$ it diverges algebraically in the thermodynamic continuum limit. This enhancement mechanism is fundamentally different from the well-established critical enhancement in quantum sensing, which is typically associated with the ground-state geometric (coherent) contribution~\cite{Kwok2008,Gu2009,Damski2013,Patel2013}. Here, it instead arises from the parameter sensitivity of thermal populations in the gapless continuum. Remarkably, this mechanism does not require the system to be tuned to a quantum critical point. It can also occur within a stable gapless phase whenever $\kappa_{\mathrm{inc}}^{(\mathrm{gl})}>0$. Physically, such an algebraic behavior reflects the noncommutativity between the thermodynamic and zero-temperature limits. If the zero-temperature limit is taken first in finite systems, the finite-size gap leads to an exponentially suppressed incoherent contribution. If the thermodynamic limit is taken first, the gap closes, and the low-temperature behavior instead follows the algebraic scaling in Eq.~\eqref{eq:Qinc_gapless}. For $\kappa_{\mathrm{inc}}^{(\mathrm{gl})}<0$, the incoherent QFI vanishes in both the thermodynamic limit and the zero-temperature limit, although its asymptotic scaling differs qualitatively between them.

For the coherent contribution, we adopt the same low-energy geometric scalings introduced in the gapped scenario in Eqs.~\eqref{eq:g0eta_gapped} and \eqref{eq:Geta_gapped}. Nevertheless, the divergent ground-state QFI in the gapless phase is natural because of the closing gap, as encountered in critical quantum sensors~\cite{Kwok2008,Gu2009,Damski2013,Patel2013}. By contrast, we retain $\sigma>-1$ so that the geometric contribution from thermally populated excited states remains infrared convergent.

For $\mu\leq-1$, the zero-temperature coherent QFI density is infrared divergent, and the appropriate object is the finite-temperature QFI itself rather than its difference from a finite $\mathcal{Q}_{\mathrm{coh}}(0)$. At the marginal value $\mu=-1$,
\begin{equation}
    \mathcal{Q}_{\mathrm{coh}}(T)\sim\ln\beta ,
\end{equation}
whereas for $-1-2\alpha<\mu<-1$,
\begin{equation}
    \mathcal{Q}_{\mathrm{coh}}(T)
    \sim
    \beta^{-\frac{\mu+1}{\alpha}}.
\end{equation}
For $\mu\leq-1-2\alpha$, even the finite-temperature coherent response remains infrared divergent, and an explicit infrared cutoff is required (see SI for detailed discussion). One important remark is as follows: whether or not the zero-temperature QFI is divergent can be unrelated to criticality.  As a matter of fact, our analysis above shows that the only sufficient and necessary condition for the QFI to diverge is the exponent $\mu$, which accounts for the interplay between the spectrum and matrix elements of the driving Hamiltonian $\partial_\lambda \hat H$ (see SI for detailed discussion). Given that $\mathcal{Q}_{\mathrm{coh}}(0)$ is divergent for $\mu<-1$, the issue of a finite-temperature enhancement relative to a non-divergent zero-temperature QFI is restricted to cases with $\mu>-1$. In this regime of $\mu>-1$, substituting the low-energy scalings in Eqs.~\eqref{eq:g0eta_gapped} and \eqref{eq:Geta_gapped} into the continuum form of Eq.~\eqref{eq:Qcoh_discrete} and using Eq.~\eqref{eq:continuum_replacement}, we have
\begin{equation}
    \mathcal{Q}_{\mathrm{coh}}(T)-\mathcal{Q}_{\mathrm{coh}}(0)\sim-\widetilde A_\mu\beta^{\kappa_{\mathrm{gs}}}+\widetilde B_\sigma\beta^{\kappa_{\mathrm{ex}}},
    \label{eq:Qcoh_gapless}
\end{equation}
where $\widetilde A_\mu \sim \frac{4}{\alpha} a^{-\frac{\mu+1}{\alpha}} \int dx\, x^{\frac{\mu+1}{\alpha}-1} \mathrm{sech}^2\left(\frac{x}{2}\right) >0$, while $\widetilde B_\sigma \sim \frac{B}{\alpha}a^{-\frac{\sigma+1}{\alpha}}\int dx\,x^{\frac{\sigma+1}{\alpha}-1}e^{-x}\Phi_\sigma(x)$ can have either sign. The exponents $\kappa_{\mathrm{gs}}$ and $\kappa_{\mathrm{ex}}$ are the same as in the gapped-continuum case. Eq.~\eqref{eq:Qcoh_gapless} therefore has the same algebraic form as Eq.~\eqref{eq:Qcoh_gapped_continuum} except for the activated factor $e^{-\beta\Delta_\mathrm{g}}$. 

Restricting now to the infrared-convergent regime in which the QFI density approaches a finite zero-temperature value continuously, we require $\mu>-1$ and $\sigma>-1$, corresponding to $\kappa_{\mathrm{gs}}<0$ and $\kappa_{\mathrm{ex}}<0$, together with $\kappa_{\mathrm{inc}}^{(\mathrm{gl})}<0$ for the incoherent contribution. The total low-temperature correction then takes the form
\begin{equation}
    \mathcal{Q}(T)-\mathcal{Q}(0) \sim \widetilde A_{\mathrm{inc}} \beta^{\kappa_{\mathrm{inc}}^{(\mathrm{gl})}} - \widetilde A_\mu \beta^{\kappa_{\mathrm{gs}}} + \widetilde B_\sigma \beta^{\kappa_{\mathrm{ex}}}.
    \label{eq:Q_gapless}
\end{equation}
In the infrared-convergent regime considered here, all three exponents are negative so that each low-temperature correction vanishes as $T\to0$. Differentiating with respect to $\beta$ gives
\begin{equation}
\begin{split}
    \partial_\beta\mathcal{Q} \sim\;& \widetilde A_{\mathrm{inc}} \kappa_{\mathrm{inc}}^{(\mathrm{gl})}  \beta^{\kappa_{\mathrm{inc}}^{(\mathrm{gl})}-1}  - \widetilde A_\mu  \kappa_{\mathrm{gs}} \beta^{\kappa_{\mathrm{gs}}-1}  + \widetilde B_\sigma \kappa_{\mathrm{ex}} \beta^{\kappa_{\mathrm{ex}}-1}.
    \label{eq:Q_gapless_derivative}
\end{split}
\end{equation}
The low-temperature behavior is thus controlled by the largest algebraic exponent,
\begin{equation}
    \kappa_*^{(\mathrm{gl})} =
    \max\left\{  \kappa_{\mathrm{inc}}^{(\mathrm{gl})},  \kappa_{\mathrm{gs}}, \kappa_{\mathrm{ex}} \right\}.
\end{equation}
Expressing the leading correction as $\mathcal{Q}(T)-\mathcal{Q}(0) \sim \widetilde C_*\beta^{\kappa_*^{(\mathrm{gl})}}$, we have
\begin{equation}
    \partial_\beta\mathcal{Q} \sim \widetilde C_* \kappa_*^{(\mathrm{gl})} \beta^{\kappa_*^{(\mathrm{gl})}-1}.
\end{equation}
Since all exponents are negative in the convergent regime considered here, the QFI increases upon heating from zero temperature if and only if $\widetilde C_*>0$. Such a condition for temperature-enhanced QFI is analogous to that in the gapped-continuum case.

This criterion shares the same physical mechanisms as in the gapped-continuum case: thermal population sensitivity, coherent contribution from low-energy excited states, and the loss of ground-state coherent contribution. The essential difference lies in the asymptotic form of the low-temperature correction relative to the zero-temperature value, i.e., $\mathcal{Q}(T)-\mathcal{Q}(0)$. In the gapped regime, the activated factor $e^{-\beta\Delta_\mathrm{g}}$ guarantees that the correction vanishes as $T\to0$ for any finite algebraic exponent. In the gapless regime, the correction is purely algebraic, and a convergence to finite zero-temperature QFI requires $\kappa_*^{(\mathrm{gl})}<0$.

\subsubsection{Relation to critical exponents}

The low-energy exponents $\alpha$, $\gamma$, $\mu$, and $\sigma$ introduced above may appear artificial. However, at a continuous quantum phase transition point, we show that some of them are directly related to the conventional critical exponents in what follows. 

Suppose that $\lambda$ is the relevant parameter driving the transition. Close to the critical point, the low-energy gap obeys the finite-size scaling form~\cite{Sachdev2011,Campostrini2014,Wouters2022,He2023,Yousefjani2023,Yousefjani2025}
\begin{equation}
    \Delta(L,\lambda) = L^{-z} \Phi\!\left(L^{1/\nu}|\lambda-\lambda_c|\right),
    \label{Eq:FSS}
\end{equation}
where $z$ is the dynamical critical exponent and the correlation length diverges as $\xi\sim|\lambda-\lambda_c|^{-\nu}$. At criticality, $\Delta(L,\lambda_c)\sim L^{-z}$. With an isometric lattice convention $\eta_{\mathrm{IR}}\sim L^{-d}$, comparing this with the low-energy dispersion $\Delta(\eta)\sim\eta^\alpha$ gives
\begin{equation}
    \alpha=\frac{z}{d}.
    \label{eq:alpha_critical}
\end{equation}
Thus, $\alpha$ directly corresponds to the critical dispersion.

The exponent $\gamma$ characterizes how the low-energy spectrum responds to the estimated parameter. For a relevant perturbation, differentiating Eq.~\eqref{Eq:FSS} gives $\partial_\lambda\Delta(L,\lambda_c)\sim L^{1/\nu-z}$. Comparing this with $\partial_\lambda\Delta(\eta)\sim\eta^\gamma$ yields
\begin{equation}
    \gamma=\frac{z-1/\nu}{d}.
    \label{eq:gamma_critical}
\end{equation}
Consequently, the incoherent exponent becomes
\begin{equation}
    \kappa_{\mathrm{inc}}^{(\mathrm{gl})} = 2-\frac{2\gamma+1}{\alpha} = \frac{2/\nu-d}{z},
    \label{eq:kappa_inc_critical}
\end{equation}
showing that the low-temperature scaling of the incoherent QFI density is fixed by the universality class.

The ground-state geometric exponent $\mu$ can be similarly related to the critical scaling of the fidelity susceptibility. Near a continuous quantum critical point, the divergent part of the ground-state QFI, also equivalent to the fidelity susceptibility, scales as $\chi_F^{\mathrm{sing}}\sim L^{2/\nu}$~\cite{Campos2007,Albuquerque2010,Mukherjee2011}. On the other hand, $g_{0\eta}\sim\eta^\mu$ gives
$\mathcal{Q}_{\mathrm{coh}}^{\mathrm{sing}}(0)\sim\int_{\eta_{\mathrm{IR}}}d\eta\,\eta^\mu$.
Using the infrared cutoff $\eta_{\mathrm{IR}}\sim L^{-d}$ set by the finite system size and restoring the volume factor $V=L^d$, matching the divergent finite-size scaling gives
\begin{equation}
    \mu=-\frac{2}{d\nu}.
    \label{eq:mu_critical}
\end{equation}
This relation directly reproduces the infrared classification discussed above: $d>2/\nu$ corresponds to $\mu>-1$ and an infrared-convergent ground-state QFI density, $d=2/\nu$ gives the marginal logarithmic case, and $d<2/\nu$ leads to an infrared-divergent zero-temperature QFI density, as discussed in many critical sensing works~\cite{Zanardi2008,Albuquerque2010,Mukherjee2011,Thakurathi2012}. Therefore, a continuous quantum critical point does not necessarily exhibit a divergent QFI density, which occurs only for $d<2/\nu$.

Combining Eqs.~\eqref{eq:alpha_critical} and \eqref{eq:mu_critical}, the exponent associated with the ground-state geometric contribution becomes
\begin{equation}
    \kappa_{\mathrm{gs}} = -\frac{\mu+1}{\alpha}  = \frac{2/\nu-d}{z}=\kappa_{\mathrm{inc}}^{(\mathrm{gl})}.
    \label{eq:kappa_gs_critical}
\end{equation}
Remarkably, this is identical to the incoherent scaling exponent if their corresponding coefficients are nonzero. Thus, although the incoherent and coherent contributions originate from fundamentally distinct mechanisms, their leading algebraic low-temperature scaling at criticality always coincides.

The exponent $\sigma$ has a different interpretation. It characterizes how the geometric response of low-energy excited states differs from that of the ground state, rather than the scaling of the ground-state geometry itself. It therefore depends on the structure of excited-state matrix elements and is not, in general, determined solely by the standard critical exponents $z$, $\nu$, or $d$. Only if the excited-state and ground-state geometric responses share the same leading-order low-energy scaling does one obtain $\sigma=\mu$. More generally, $\sigma$ encodes features of the quantum geometry of low-lying excited states beyond those captured by the conventional universality class.

\begin{figure*}
  \includegraphics[width=0.97\linewidth]{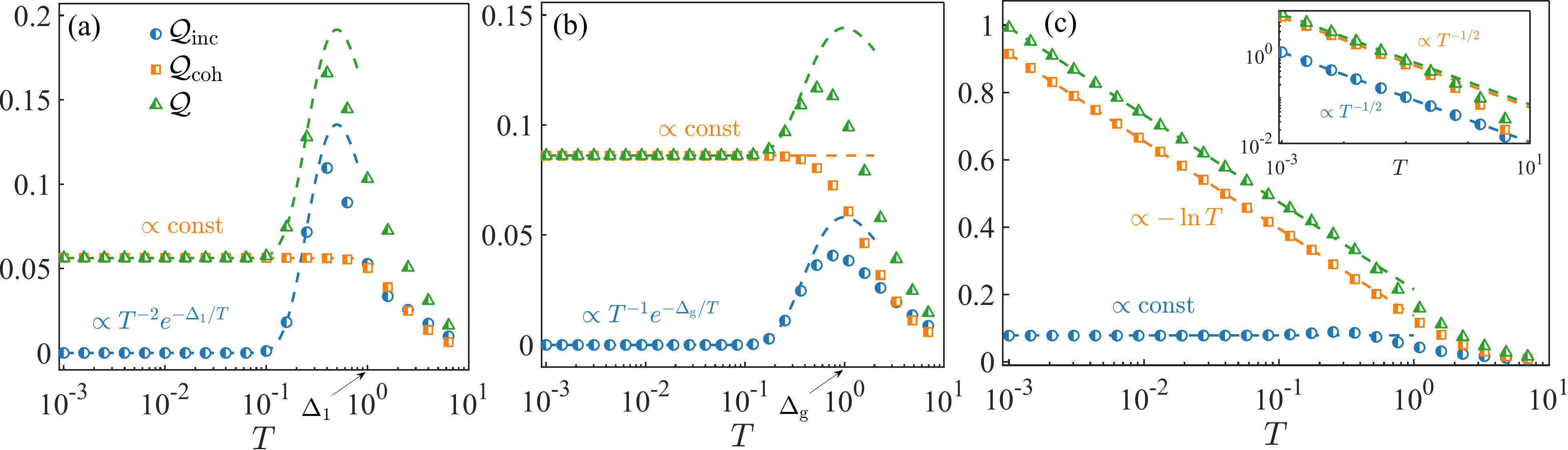}
    \caption{
    The QFI density $\mathcal{Q}$ as a function of temperature $T$ for the semi-Dirac model, of its incoherent, coherent, and total values, respectively. (a) QFI densities of the system with a discrete spectrum and $\lambda=0.5$, $L_x=L_y=4$. The ground-state energy gap is denoted as $\Delta_1$. (b)-(c) QFI densities in the gapped- and gapless-continuum cases, with the unknown parameter set as $\lambda=0.5,-0.5$ and system size $L_x=L_y=2^{12}$. The QFI densities together with their asymptotes at the critical point $\lambda=0$ are depicted in the inset of panel (c). The ground-state energy gap in the gapped case is denoted as $\Delta_\mathrm{g}$. In all panels, the incoherent, coherent, and total QFI densities, $\mathcal{Q}_{\rm inc}$, $\mathcal{Q}_{\rm coh}$, and $\mathcal{Q}$, are shown by the blue, orange, and green scattered markers, respectively. Dashed lines with text in corresponding colors show analytical results based on the formulas summarized in Table~\ref{tab:thermal_qfi_summary}.
    }
    \label{fig:QFI_semidirac}
\end{figure*}

\subsection{Computational results} \label{sec:numerics} 

In the following computational analysis, we consider several systems with translational invariance. The total Hamiltonian is thus decomposed as
\begin{equation}
    \hat{H}(\lambda)=\sum_\mathbf{k}\hat{h}(\mathbf{k},\lambda),
\end{equation}
where $\hat h(\mathbf{k},\lambda)$ is the single-particle Hamiltonian at mode $\mathbf{k}$.

\subsubsection{Semi-Dirac model}

We first consider the semi-Dirac Bloch Hamiltonian, which is well studied both theoretically and experimentally~\cite{Montambaux2009,Banerjee2009,tarruell2012creating} and reads as
\begin{equation}
    \hat{h}(\mathbf{k},\lambda) = (\lambda+k_x^2)\hat{\sigma}_x+k_y\hat{\sigma}_y,
    \label{eq:semi_dirac_h}
\end{equation}
where $\lambda$ is the parameter to be estimated, $\hat \sigma_x$ and $\hat\sigma_y$ are Pauli operators. The system is gapped for $\lambda>0$, semi-Dirac at $\lambda=0$, and develops two Dirac points at $(k_x,k_y)=(\pm\sqrt{-\lambda},0)$ for $\lambda<0$. Diagonalizing the $2\times 2$ block $\hat{h}(\mathbf{k},\lambda)$ gives
\begin{equation}
    \epsilon_{\mathbf{k}}=\sqrt{(\lambda+k_x^2)^2+k_y^2}, \qquad e^{i\phi_{\mathbf{k}}} = \frac{\lambda+k_x^2+i k_y}{\epsilon_{\mathbf{k}}},
\end{equation}
the upper and lower single-particle eigenvalues and eigenstates are
\begin{equation}
    \epsilon_{\mathbf{k},\pm} = \pm\epsilon_{\mathbf{k}}, \qquad
    |u_{\mathbf{k},\pm}\rangle =
    \frac{1}{\sqrt{2}}
    \begin{pmatrix}
        1\\
        \pm e^{i\phi_{\mathbf{k}}}
    \end{pmatrix}.
\end{equation}
Their energy response is
\begin{equation}
    \partial_\lambda\epsilon_{\mathbf{k}} = \frac{\lambda+k_x^2}{\epsilon_{\mathbf{k}}},
    \label{eq:semi_dirac_energy_response}
\end{equation}
while the interband quantum geometry element is
\begin{equation}
    g_{+-}(\mathbf{k}) = \left|  \langle u_{\mathbf{k},+}|  \partial_\lambda u_{\mathbf{k},-}\rangle \right|^2 =  \frac{k_y^2}{4\epsilon_{\mathbf{k}}^4}.
    \label{eq:semi_dirac_metric}
\end{equation}

For a finite system of area $A=L_xL_y$ with periodic boundary conditions, the discrete momenta are $k_i=\frac{2\pi n_i}{L_i}$. Since different momentum sectors are independent, the incoherent and coherent QFI densities are additive among all the modes as
\begin{equation}
    \mathcal{Q}_{\mathrm{inc}} = \frac{1}{A} \sum_{\mathbf{k}}\beta^2  \mathrm{sech}^2 \left(\beta\epsilon_\mathbf{k}\right) \left( \partial_\lambda\epsilon_\mathbf{k} \right)^2 ,
    \label{eq:semi_dirac_Qinc_sum}
\end{equation}
and
\begin{equation}
    \mathcal{Q}_{\mathrm{coh}} =  \frac{4}{A} \sum_{\mathbf{k}}  \tanh^2(\beta\epsilon_\mathbf{k}) g_{+-}(\mathbf{k}).
    \label{eq:semi_dirac_Qcoh_sum}
\end{equation}
For any finite $A$, the spectrum remains discrete, and at sufficiently low temperature only low-lying momentum modes near the band edge contribute. In the thermodynamic limit, the momentum spacing vanishes, and the discrete sum becomes a continuous integral. The same model therefore realizes the gapped- and gapless-continuum regimes discussed above. A simplification applies for the coherent contribution: in each independent two-level block, the upper and lower states share the same quantum geometry element, i.e., $g_{-+}=g_{+-}$, so the correction in thermal response $\mathcal{G}_+(T)-\mathcal{G}_-(T)$ also vanishes for arbitrary temperature. Consequently, the low-temperature correction of the coherent QFI is governed by the ground-state channel, especially the modes near the minimum band separation. The continuum scaling is therefore characterized by only the three exponents $\alpha$, $\gamma$, and $\mu$.

For a finite system, the sufficiently low-temperature behavior is therefore governed by the discrete-spectrum result derived in Sec.~\ref{sec:low_temperature}. In particular, when the lowest relevant excitation gap has a nonzero response to $\lambda$, the positive incoherent contribution dominates asymptotically and produces an initial enhancement of the QFI upon heating away from zero temperature, as shown in Fig.~\ref{fig:QFI_semidirac}(a).

We next turn to the continuum limit. For $\lambda>0$, the band edge is quadratic in both momentum directions. Accordingly, the low-energy density of states is constant near the excitation threshold, while Eqs.~\eqref{eq:semi_dirac_energy_response} and \eqref{eq:semi_dirac_metric} give $(\alpha,\gamma,\mu)=(1,1,1)$. The corresponding low-temperature exponents are
\begin{equation}
    \kappa_{\mathrm{inc}}^{(\mathrm g)}=1, \qquad \kappa_{\mathrm{gs}}=-2.
\end{equation}
Since $\kappa_{\mathrm{inc}}^{(\mathrm g)}>\kappa_{\mathrm{gs}}$ and the excited-state geometric term is absent in the finite-temperature correction, the incoherent contribution rather dominates the enhancement upon heating. Moreover, $\partial_\lambda\Delta_\mathrm{g}\neq0$ ensures a finite, positive coefficient, so the total QFI density increases upon heating from zero temperature. This provides a direct realization of the gapped-continuum regime discussed above and is shown in Fig.~\ref{fig:QFI_semidirac}(b).

\begin{figure*}
  \includegraphics[width=0.97\linewidth]{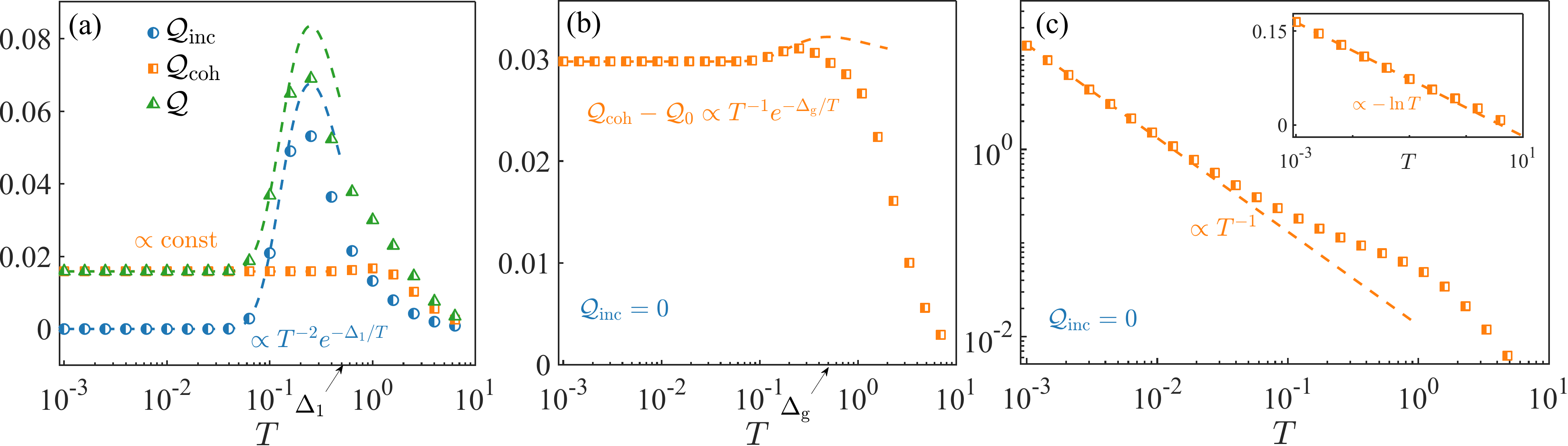}
    \caption{
    The QFI density $\mathcal{Q}$ as a function of temperature $T$ for the pseudospin-1 model, of its incoherent, coherent, and total values, respectively. (a) QFI densities of the system with a discrete spectrum and $\delta_T=10$, $L_x=L_y=4$. The ground-state energy gap is denoted as $\Delta_1$. (b)-(c) Coherent QFI density in the gapped- and gapless-continuum cases, with the control parameter set to $\delta_T=10,5$ and system size $L_x=L_y=2^{12}$. Coherent QFI density together with its asymptote at the critical point $\delta_T=8$ is depicted in the inset of panel (c). The ground-state energy gap in the gapped case is denoted as $\Delta_\mathrm{g}$. In all panels, the incoherent, coherent, and total QFI densities, $\mathcal{Q}_{\rm inc}$, $\mathcal{Q}_{\rm coh}$, and $\mathcal{Q}$, are shown by the blue, orange, and green scattered markers, respectively. Dashed lines with text in corresponding colors show analytical results based on the formulas summarized in Table~\ref{tab:thermal_qfi_summary}.
    }
    \label{fig:QFI_pseudo}
\end{figure*}

In the gapless regime with $\lambda<0$, the lower and upper bands touch linearly at $(k_x,k_y)=(\pm\sqrt{-\lambda},0)$, so again the Eqs.~\eqref{eq:semi_dirac_energy_response} and \eqref{eq:semi_dirac_metric} give $(\alpha,\gamma,\mu)=(1/2,0,-1)$. Therefore, the low-temperature exponent of the incoherent part is
\begin{equation}
    \kappa_{\mathrm{inc}}^{(\mathrm{gl})}=0.
\end{equation}
Since $\mu=-1$, the ground-state channel gives the infrared-divergent result as $\mathcal{Q}_\mathrm{coh}\sim \ln\beta$, while the incoherent QFI serves as the subleading order, i.e., $\mathcal{Q}_\mathrm{inc}\sim \mathrm{const}$. Therefore, the ground-state geometric divergence dominates over the gapless spectral divergence in the low-temperature regime, as shown in Fig.~\ref{fig:QFI_semidirac}(c).

At the semi-Dirac point $\lambda=0$, the anisotropic band touching gives $(\alpha,\gamma,\mu)=(2/3,0,-4/3)$. Since $\mu<-1$, the zero-temperature coherent QFI density is again infrared divergent. Therefore, the finite-temperature correction in $\mathcal{Q}_{\mathrm{coh}}(T)-\mathcal{Q}_{\mathrm{coh}}(0)$ is no longer applicable. Instead, the infrared-divergent analysis gives $\mathcal{Q}_{\mathrm{coh}}(T)\sim\beta^{1/2}$. Hence, both the incoherent and coherent contributions share the same leading algebraic scaling, $\mathcal{Q}_{\mathrm{inc}}\sim\mathcal{Q}_{\mathrm{coh}}\sim\beta^{1/2}$. The low-temperature QFI therefore reflects both the infrared divergence of the gapless spectrum and the ground-state geometric response, rather than a finite-temperature enhancement relative to the zero-temperature value, as shown in the inset of Fig.~\ref{fig:QFI_semidirac}(c).

\subsubsection{Pseudospin-1 Rashba lattice model}

As the second example, we consider a two-dimensional pseudospin-$1$ Rashba lattice model of Ref.~\cite{Hou2020}. Choosing the hopping and Rashba coupling as the energy units, the single-particle Hamiltonian reads
\begin{equation}
\begin{aligned}
\hat{h}(\mathbf{k},\lambda)=&-2\sin k_y\,\hat{S}_x-2\sin k_x\,\hat{S}_y-(\cos k_x+\cos k_y)\hat{S}_z^2\\&+\frac{\delta_T}{4}\hat{S}_z^2+\frac{\lambda}{2}\hat{S}_z ,
\end{aligned}
\label{eq:spin1_rashba}
\end{equation}
where $\hat{S}_x,\hat{S}_y,\hat{S}_z$ are the spin-1 angular-momentum operators. Here $\delta_T$ controls the low-energy band structure, while we take the vector Zeeman field $\lambda$ as the parameter to be estimated near the time-reversal-symmetric point $\lambda=0$. Diagonalizing the $3\times 3$ block gives eigenenergies and their corresponding eigenstates $\hat{h}(\mathbf{k},\lambda)\ket{u_{\mathbf{k},m}}=\epsilon_{\mathbf{k},m}\ket{u_{\mathbf{k},m}}$ with $m=-1,0,1$ labeling the three bands (see their explicit forms in SI). For this three-band model, the lowest band is gapped from the other bands for $\delta_T>8$, quadratically touches the middle band for $0<\delta_T<8$, and joins a linear three-band touching at criticality.

For a finite system with size $A=L_xL_y$, we consider a single particle filled in each momentum sector. Notably, the perturbation term $\partial_\lambda \hat{h}(\mathbf{k},\lambda)=\frac{1}{2}\hat{S}_z$ is off-diagonal in the eigenbasis, and hence the Hellmann-Feynman theorem guarantees a zero energy response. Therefore, each block has zero incoherent QFI, except for a few high-symmetry points such as $\Gamma=(0,0)$, $X=(0,\pi)$, and $M=(\pi,\pi)$, where all the transverse fields vanish. Therefore, the exponent $\gamma$ is absent in the continuum limit. Nonetheless, such incoherent contributions given by isolated special momenta are still significant in the case of small lattices. Due to the independent nature of momentum blocks, the coherent QFI density is additive among thermally weighted quantum geometry elements
\begin{equation}
    \mathcal{Q}_\mathrm{coh}=\frac{4}{A}\sum _\mathbf{k}\sum_{(i,j)\in\{(-1,0),(0,+1)\}}\frac{(p_{\mathbf{k},i}-p_{\mathbf{k},j})^2}{p_{\mathbf{k},i}+p_{\mathbf{k},j}}g_{ij}(\mathbf{k}),
\end{equation}
with $p_{\mathbf{k},i}$ being the weight and $g_{ij}(\mathbf{k})=|\braket{u_{\mathbf{k},i}|\partial_\lambda u_{\mathbf{k},j}}|^2$. The three-band structure introduces an independent excited-state geometric contribution. The middle band couples to both neighboring bands, whereas the lower band couples only to the middle due to the vanishing matrix element $\braket{u_{\mathbf{k},-1}|J_z|u_{\mathbf{k},+1}}$. Their coherent responses therefore differ, and the exponent $\sigma$ is generally distinct from the ground-state geometric exponent $\mu$. This contribution is absent in the previous semi-Dirac two-band example.

For a finite gapped lattice, the lowest excitation is separated from the ground state by $\Delta_1=(\delta_T-8)/4$. The middle and upper bands are degenerate due to the conserved $J_z$ and thereby develop a nonzero incoherent QFI as $\mathcal{Q}_\mathrm{inc}\sim \beta^2e^{-\beta\Delta_1}$, and the QFI increases initially upon heating, as shown in Fig.~\ref{fig:QFI_pseudo}(a). As system size increases, the momentum sum approaches a continuum integral, and these isolated band-touching contributions vanish from the density.

Next, we turn to the gapped continuous case with $\delta_T>8$. The excitation edge is quadratic near $\Gamma$. Using the continuum coordinate $\eta\sim k^2$, the ground-to-middle geometric tensor scales as $g_{-1,0}(\mathbf{k})\sim \eta$, while the excited pair geometric tensor scales as $g_{0,+1}(\mathbf{k})\sim \eta^{-2}$ (see their general forms in SI). Thus, $(\alpha,\mu,\sigma)=(1,1,-2)$ and the corresponding low-temperature exponents are
\begin{equation}
    \kappa_{\mathrm{gs}}=-2,\qquad \kappa_{\mathrm{ex}}=1.
\end{equation}
The middle-to-upper channel thus dominates over the ground-to-middle one and produces an initial enhancement that is purely coherent. Notably, though the exponent $\sigma<-1$ implies a divergent response from the excited-state channel, such a divergence is suppressed by the exponential thermal factor due to a finite gap $\Delta_\mathrm{g}$, i.e., $\mathcal{Q}-\mathcal{Q}(0)=\mathcal{Q}_\mathrm{coh}-\mathcal{Q}_\mathrm{coh}(0)\sim \beta e^{-\beta\Delta_\mathrm{g}}$. This result highlights the clear distinction from the semi-Dirac model where the heating only deteriorates the coherent sensitivity, as shown in Fig.~\ref{fig:QFI_pseudo}(b).

In the gapless regime with $0<\delta_T<8$, the lower pair touches quadratically at $\Gamma$, while the upper band remains separated. The geometric scalings are reversed: $g_{-1,0}(\mathbf{k})\sim\eta^{-2}$ and $g_{0,+1}(\mathbf{k})\sim\eta$, giving $(\alpha,\mu,\sigma)=(1,-2,1)$. Consequently,
\begin{equation}
    \kappa_{\mathrm{gs}}=1,\qquad \kappa_{\mathrm{ex}}=-2.
\end{equation}
Since $\mu<-1$, the zero-temperature QFI is infrared divergent, while a finite-temperature excited-state channel grows as $T^2$, serving as the subleading order. Therefore, the total QFI density decreases upon heating in the low-temperature regime, i.e., $\mathcal{Q}=\mathcal{Q}_\mathrm{coh}\sim \beta$, as shown in Fig.~\ref{fig:QFI_pseudo}(c).

Finally, at $\delta_T=8$, all three bands meet at $\Gamma$. Moreover, both gap dispersions are linear in momentum and geometric factors scale as $\eta^{-1}$, yielding $(\alpha,\mu,\sigma)=(1/2,-1,-1)$. The marginal ground-state divergence produces
\begin{equation}
    \mathcal{Q}=\mathcal{Q}_\mathrm{coh}\sim \ln\beta.
\end{equation}
Although the excited channel has geometric exponent $\sigma=\mu$, its contribution is suppressed by thermal population. Therefore, the ground-state channel produces the logarithmically divergent behavior as the leading order in the total QFI, as shown in the inset of Fig.~\ref{fig:QFI_pseudo}(c).

\subsubsection{Divergent QFI density in a gapped long-range Kitaev chain}

In the preceding examples, we have mainly focused on the regime where the ground-state geometric response is infrared convergent. Here, we turn to the infrared-divergent regime, using the long-range Kitaev chain on a ring of $L$ sites to illustrate how the QFI density can diverge at both zero and finite temperatures despite a finite excitation gap. This model is also known to exhibit multipartite entanglement in topological phases~\cite{Pezz2017}, and its momentum-space Hamiltonian is given by $\hat H(\lambda)=\sum_{k>0}\hat h(k,\lambda)$, where
\begin{equation}
\begin{aligned}
    \hat{h}(k,\lambda)=&-(J\cos k+h)(\hat n_k+\hat n_{-k}-1)\\&+\frac{\lambda}{2}\sum_{\ell=1}^{L-1}\frac{\sin(k\ell)}{\ell^s}(-i\hat c_k
    \hat c_{-k}+\mathrm{h.c.}).
\end{aligned}
\end{equation}
Here, $J>0$ is the hopping amplitude, $h$ is the chemical potential, $\lambda$ is the pairing strength and also the parameter to be estimated, and $s$ characterizes the spatial decay of the pairing interaction. We impose antiperiodic boundary conditions, such that $k=\frac{2\pi}{L}(n+\frac{1}{2})$ with $n=0,1,\ldots,L-1$. Each momentum block is described in the four-dimensional Fock space spanned by $\{|0\rangle,|k\rangle,|-k\rangle,|k,-k\rangle\}$. Diagonalization gives four eigenenergies $-\epsilon_k$, $0$, $0$, and $\epsilon_k$, where
\begin{equation}
    \epsilon_k=\sqrt{(J\cos k+h)^2+\left(\frac{\lambda \braket{k,-k|\partial_\lambda \hat h|0}}{2}\right)^2},
\end{equation}

\begin{figure}
  \includegraphics[width=0.97\linewidth]{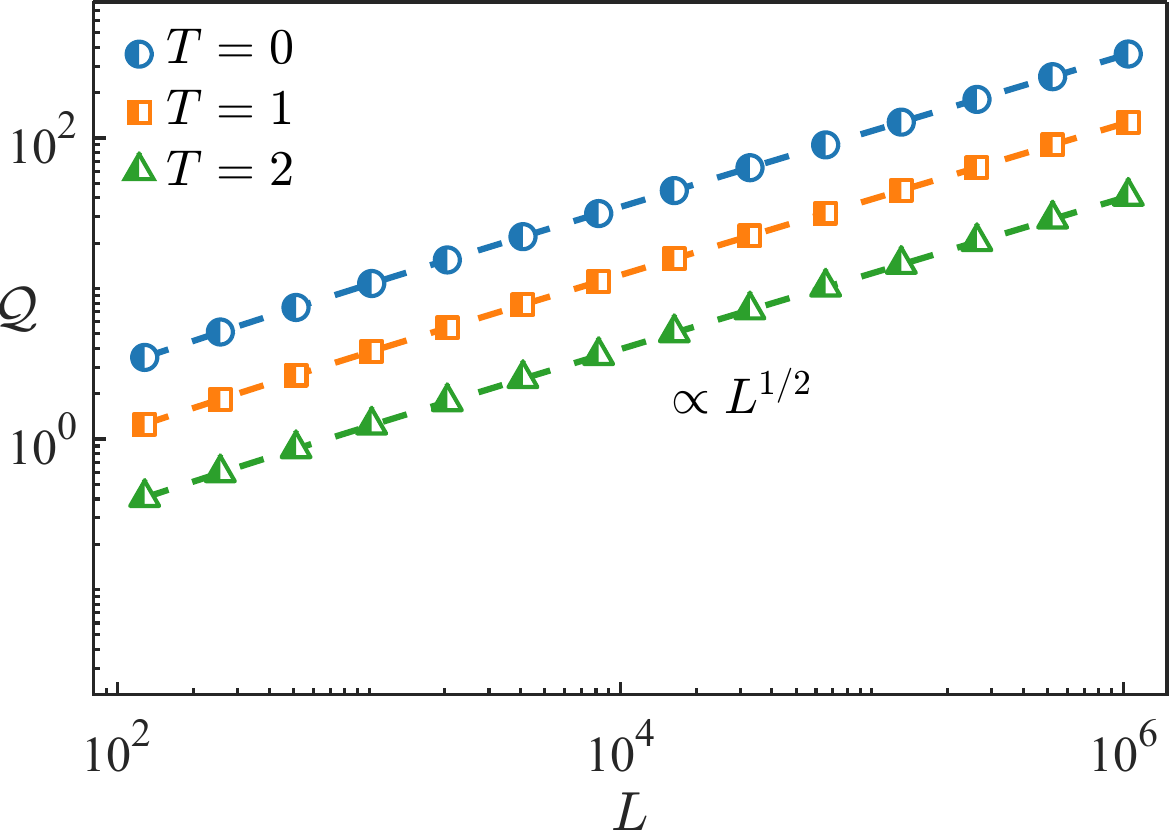}
    \caption{
    QFI density $\mathcal{Q}$ as a function of system size $L$ for the long-range Kitaev chain for several temperatures: $T=0$ (circles), $T=1$ (squares), and $T=2$ (triangles). At each temperature, $\mathcal{Q}$ grows as a power law in $L$, with the analytical asymptote $\mathcal{Q}\propto L^{1/2}$ indicated for the lowest curve.
    }
    \label{fig:QFI_kitaev}
\end{figure}

We evaluate the QFI with respect to $\lambda$ at $\lambda=0$, with fixed chemical potential $h=-2J$ and pairing exponent $s=1/4$. Near the continuum edge at $k=0$, the quasiparticle dispersion behaves as
\begin{equation}
    \epsilon_k=2J-J\cos k \simeq J+\frac{J}{2}k^2.
\end{equation}
The quasiparticle gap therefore remains finite in the thermodynamic limit. Accordingly, the corresponding continuum edge is characterized by $\Delta_\mathrm{g}=J$ and $\alpha=2$.

Despite the finite excitation gap, the long-range nature of the perturbation gives rise to a divergent ground-state geometric response. In the thermodynamic limit, the corresponding matrix element satisfies $|\langle k,-k|\partial_\lambda\hat h|0\rangle| =\left|\sum_{\ell=1}^{L-1} \ell^{-s}\sin(k\ell)\right| \sim k^{s-1}$ near $k=0$. Consequently, for $s=1/4$, the ground-state geometric element scales as
\begin{equation}
    g_{0,k,-k} =\frac{|\braket{k,-k|\partial_\lambda\hat h|0}|^2} {(2\epsilon_k)^2} \sim k^{-3/2}.
\end{equation}

\begin{figure*}
  \includegraphics[width=0.97\linewidth]{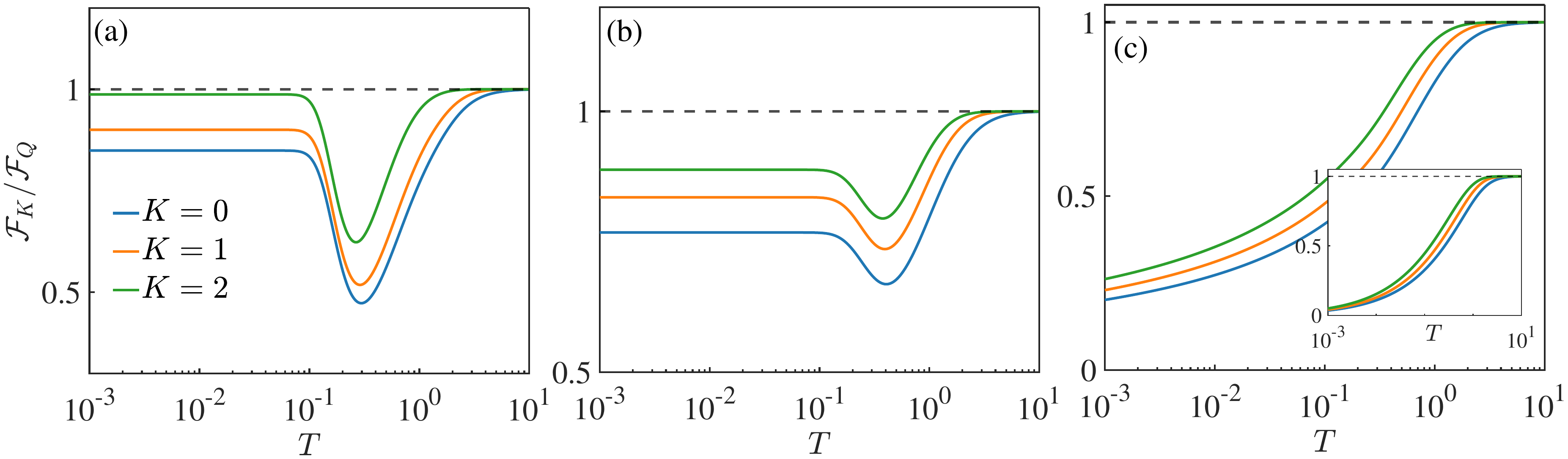}
    \caption{
    The attained fraction of available sensitivity $\mathcal{F}_K/\mathcal{F}_Q$, obtained from measuring the estimator $\hat{\lambda}_\mathrm{est}^{(K)}$, as a function of temperature $T$ for the semi-Dirac model with $K=0,1,2$, depicted in (a) discrete system with $L_x=L_y=4$ and $\lambda=0.5$, (b) gapped continuum with $L_x=L_y=2^{12}$ and $\lambda=0.5$, (c) gapless continuum with $L_x=L_y=2^{12}$ and $\lambda=-0.5$, and at semi-Dirac criticality with $\lambda=0$ in the inset of (c). The dashed horizontal lines indicate the saturation as $\mathcal{F}_K=\mathcal{F}_Q$.
    }
    \label{fig:K_sensitivity}
\end{figure*}

The corresponding geometric exponent is therefore $\mu=-3/2$. Introducing the finite-size infrared cutoff $k_{\mathrm{IR}}\sim L^{-1}$, the zero-temperature QFI density scales as
\begin{equation}
    \mathcal Q(0,L) \sim\int_{k_{\mathrm{IR}}}^{k_{\mathrm{max}}} dk\,k^{-3/2} \sim L^{1/2},
\end{equation}
where $k_{\mathrm{max}}$ is a upper cutoff for the low-energy regime. At finite temperature, all the energy response $\partial_\lambda\epsilon_k$ vanishes at $\lambda=0$, so the QFI is entirely coherent. Since the perturbation couples only the two even-parity states, the coherent QFI density is given by
\begin{equation}
    \mathcal Q_{\mathrm{coh}}(T,L)\sim L^{-1}\int_{k_\mathrm{IR}}^{k_{\max}}dk\,\left[1-\mathrm{sech}(\beta\epsilon_k)\right]g_{0,k,-k}
    \sim \beta^2 L^{1/2},
\end{equation}
due to the nonzero thermal factor $1-\mathrm{sech}(\beta J)$ at the continuum edge. This predicted scaling is confirmed by the numerical results in Fig.~\ref{fig:QFI_kitaev}, highlighting that the QFI density can diverge with system size at both zero and finite temperatures despite a finite excitation gap.

\subsection{Measurement complexity and accessibility of thermal sensitivity} \label{sec:measurement} 

After obtaining a full asymptotic description of the equilibrium QFI, we next ask how the available metrology information can be extracted through measurements. For single-parameter estimation, the QFI can be attained by a projective measurement in the eigenbasis of the SLD, with the estimator $\hat\lambda_{\rm est}=\lambda_0\hat{\mathbb{I}} +\hat L_{\lambda_0}/\mathcal F_Q$~\cite{Paris2009}. For a Gibbs state, the matrix element of $\hat L_\lambda$ in the energy eigenbasis is given by~\cite{Jiang2014}
\begin{equation}
    (\hat{L}_\lambda)_{mn}=-2\frac{\tanh\!\left[\frac{\beta}{2}(E_m-E_n)\right]}{E_m-E_n}(\hat{H}_1)_{mn}+\beta\braket{\hat{H}_1}\delta_{mn}.
    \label{Eq:thermal_SLD}
\end{equation}
Here $\delta_{mn}$ denotes the Kronecker delta and $\braket{\hat X}\equiv\mathrm{Tr}(\hat\rho_\lambda\hat X)$ denotes the expectation value of $\hat X$ under $\hat \rho_\lambda$. If $[\hat{H},\partial_\lambda \hat{H}]=0$, $\hat{H}_1$ is diagonal in the energy eigenbasis and the SLD reduces to $\hat{L}_\lambda=-\beta(\hat H_1-\braket{\hat H_1})$. The optimal measurement basis is then directly determined by $\hat{H}_1$ and thus parameter-independent, giving rise to an achievable global optimal measurement. %The same form is recovered to leading order in the high-temperature limit, where $\tanh[\beta(E_m-E_n)/2]\simeq\beta(E_m-E_n)/2$ and the transition-frequency dependence of the SLD disappears.

For $[\hat{H},\hat{H}_1]\neq0$, the optimal observable acquires a more complex structure with nontrivial dependence on the transition frequency $E_n-E_m$. Krylov-subspace hierarchies~\cite{Zhang2025,alishahiha2026krylov} have recently been adopted to establish lower bounds and identify convergence of the QFI. Since the exact SLD in Eq.~\eqref{Eq:thermal_SLD} is an even function of the transition frequency, we instead build a measurement operator hierarchy from nested commutators with the probe Hamiltonian. To this end, we introduce the Hermitian operator sequence
\begin{equation}
    \hat{C}_0=\hat{H}_1-\braket{\hat{H}_1},\qquad \hat{C}_{k+1}=[\hat{H},[\hat{H},\hat{C}_k]], 
\end{equation}
with a non-negative $k\in\mathbb{Z}$. In the energy eigenbasis, unraveling the nested commutator gives $(\hat C_k)_{mn}=(E_m-E_n)^{2k}(\hat H_1-\braket{\hat H_1})_{mn}$, so higher $k$ resolves finer transition-frequency dependence of the SLD. Orthogonalizing $\{\hat{C}_k\}$ with respect to $(\hat X,\hat Y)_\rho=\mathrm{Tr}[\hat\rho_\lambda(\hat X\hat Y+\hat Y\hat X)]/2$ gives the orthonormal operator basis $\{\hat B_k\}$ through
\begin{equation}
    \hat{\widetilde B}_k=\hat C_k-\sum_{j=0}^{k-1}(\hat B_j,\hat C_k)_\rho\hat B_j,\qquad
    \hat B_k=\frac{\hat{\widetilde B}_k}{\sqrt{(\hat{\widetilde B}_k,\hat{\widetilde B}_k)_\rho}}.
\end{equation}
The SLD and QFI can then be expanded as
\begin{equation}
    \hat L_\lambda=\sum_{k=0}^\infty \ell_k\hat B_k,\qquad \mathcal F_Q=\sum_{k=0}^\infty \ell_k^2.
\end{equation}
This hierarchy has a simple physical meaning. For a local $\hat H_1$ and a finite-range interacting Hamiltonian, successive commutators generate increasingly nonlocal terms~\cite{Parker2019}, so the corresponding $\ell_k$ and $\hat B_k$ generally indicate the amount of information restored in the successively higher nonlocality. 

Truncation of such a hierarchy to the first $K+1$ orders gives the approximate SLD
\begin{equation}
    \hat L_\lambda^{(K)}=\sum_{k=0}^{K}\ell_k\hat B_k,\qquad
    \mathcal F_K=\sum_{k=0}^{K}\ell_k^2.
\end{equation}
Generally, a projective measurement of the full SLD can be experimentally challenging due to its highly nonlocal structure. However, such low-order truncation of the hierarchy restricts the spatial nonlocality and simplify experimental measurements. In a local estimation scenario, the sensitivity $\mathcal{F}_K$ is obtained through measuring the estimator corresponding to the $K$-th order $\hat{\lambda}_{\mathrm{est}}^{(K)}=\lambda_0\hat{\mathbb I}+\hat L_{\lambda_0}^{(K)}/\mathcal F_K$ near $\lambda_0$. Since $\braket{\hat L_{\lambda_0}^{(K)}}=0$ and $\left.\partial_\lambda\mathrm{Tr}[\hat\rho_\lambda\hat L_{\lambda_0}^{(K)}]\right|_{\lambda_0}=\mathcal F_K$, the estimator is locally unbiased. Moreover,
\begin{equation}
    \left\langle\left(\hat{\lambda}_{\mathrm{est}}^{(K)}-\lambda_0\right)^2\right\rangle_{\lambda_0}
    =\frac{\left\langle\left(\hat L_{\lambda_0}^{(K)}\right)^2\right\rangle_{\lambda_0}}{\mathcal F_K^2}
    =\frac{1}{\mathcal F_K}.
\end{equation}
The Cram\'er--Rao bound for the projective measurement of $\hat L_{\lambda_0}^{(K)}$ therefore implies
\begin{equation}
    \mathcal F_K\leq \mathcal F_C[\hat L_{\lambda_0}^{(K)}]\leq\mathcal F_Q.
\end{equation}
Here $\mathcal F_C[\hat L_{\lambda_0}^{(K)}]$ denotes the classical Fisher information associated with the projective measurement in the eigenbasis of $\hat L_{\lambda_0}^{(K)}$. The first equality holds only when the residual SLD operator $\hat L_{\lambda_0}-\hat L_{\lambda_0}^{(K)}$ projects every eigenstate of $\hat L_{\lambda_0}^{(K)}$ onto the null space (see SI for the proof), while the second equality corresponds to the usual condition when $\hat{L}_{\lambda_0}^{(K)}$ maximizes the classical Fisher information. 

To characterize how fast the quantum-limited sensitivity becomes accessible with an increasing operator order $K$, we quantify the attained fraction of the QFI by the ratio $\mathcal F_K/\mathcal F_Q$ for the truncated estimation scheme up to order $K=2$. In Figs.~\ref{fig:K_sensitivity}(a)-(c), we depict the attainable sensitivity ratio $\mathcal{F}_K/\mathcal{F}_Q$ as a function of temperature with the order $K$ varying among $K=0,1,2$ for discrete, gapped, gapless continuum, and critical cases, respectively. Not surprisingly, the zeroth-order operator $\partial_\lambda \hat H$ always suffices to saturate the quantum limit $\mathcal{F}_K=\mathcal{F}_Q$ at high temperature, and increasing $K$ improves the attained ratio $\mathcal{F}_K/\mathcal{F}_Q$. In discrete and gapped continuum scenarios, the attainable information mostly comes from the ground-state coherent contribution $\mathcal{Q}_\mathrm{coh}$ at low temperature $\beta\Delta_{1}\gg1$, and the SLD weight reduces as $-2\tanh\Big[\frac{\beta(E_m-E_0)}{2}\Big]/(E_m-E_0)\sim-2/\Delta_{1}$, both of which hardly change upon cooling, in line with the initial plateau in panels (a) and (b). As the system heats up to an intermediate temperature $\beta\Delta_1\sim O(1)$, additional excited-state channels in $\mathcal{Q}_\mathrm{coh}$ contribute together so that the SLD structure is much more complicated, which makes the lower order $K$ insufficient to saturate QFI. In gapless and critical cases, the low-temperature plateau shifts toward the infrared regime $\beta\to\infty$, so the QFI is still difficult to capture with only a few orders of $K$ even at low temperature.

\begin{figure}
  \includegraphics[width=0.97\linewidth]{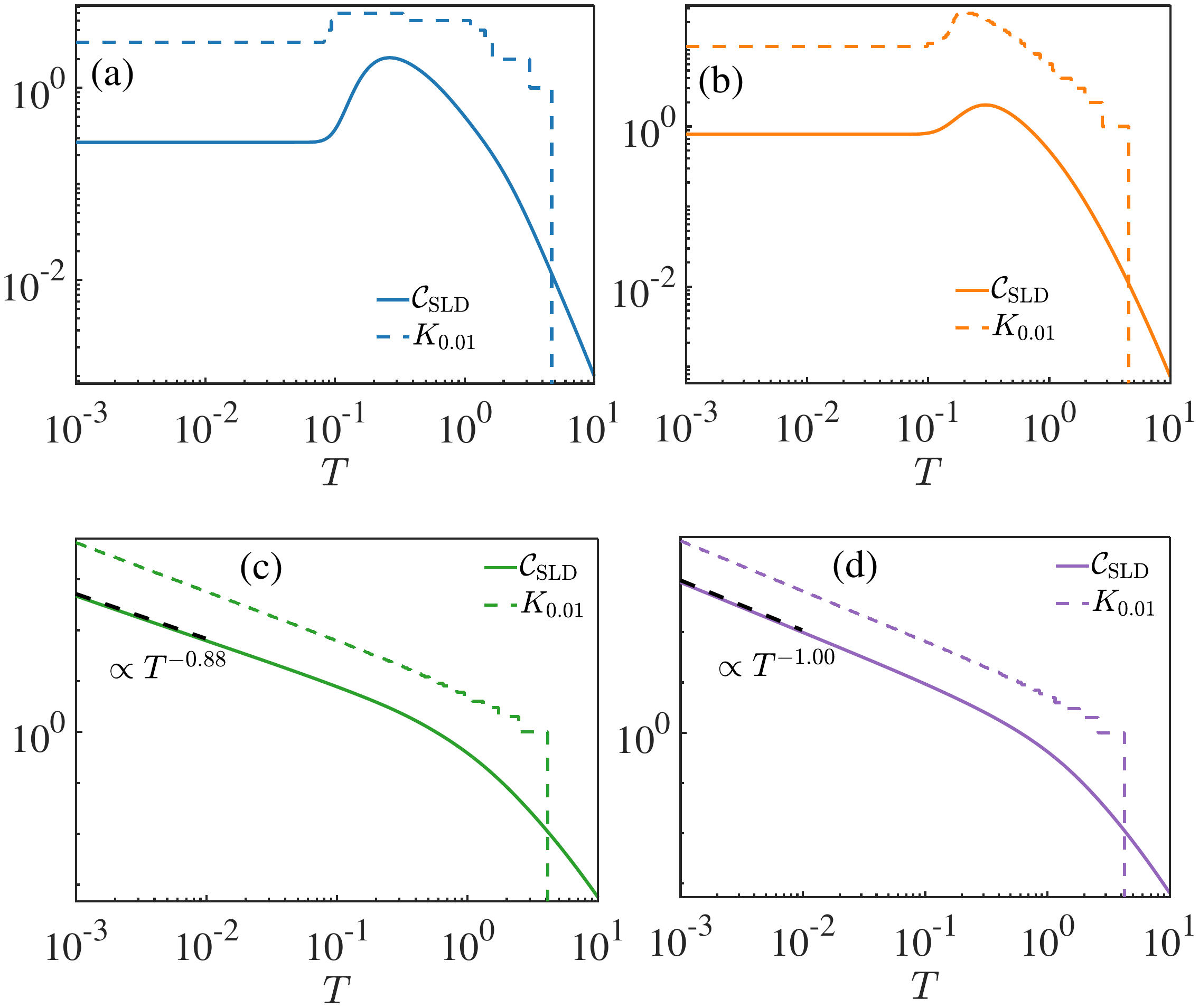}
    \caption{
    The SLD complexity, $\mathcal C_\mathrm{SLD}$ (solid lines), and the minimum order recovering $99\%$ of QFI, $K_{0.01}$ (dashed lines), versus temperature for the semi-Dirac model in the four distinct cases drawn from Fig.~\ref{fig:K_sensitivity} in blue, orange, green, and purple, respectively. The black dashed lines in panels (c) and (d) indicate the low-temperature fittings of $\mathcal{C}_\mathrm{SLD}$.
    }
    \label{fig:SLD_com}
\end{figure}

While $\mathcal F_K/\mathcal F_Q$ characterizes the sensitivity attained when the hierarchy is truncated at order $K$, it is useful to summarize the overall operator-order requirement by a single quantity. Therefore, we introduce the SLD complexity~\cite{alishahiha2026krylov} as
\begin{equation}
    \mathcal C_{\rm SLD}=\frac{1}{\mathcal F_Q}\sum_{k=0}^{\infty}k\,\ell_k^2.
\end{equation}
Since $\ell_k^2/\mathcal F_Q$ gives the normalized SLD weight at order $k$, $\mathcal C_{\rm SLD}$ characterizes the average operator order over which the quantum-limited sensitivity is recovered. In Fig.~\ref{fig:SLD_com}, we plot the SLD complexity versus temperature for the above-discussed four cases. Thanks to the simple form of SLD at high temperature, the $\mathcal{C}_\mathrm{SLD}$ vanishes as $T\to\infty$, indicating that $H_1$ itself suffices to saturate the quantum limit. For discrete and gapped cases, the low-temperature QFI can be recovered by relatively low nonlocality. However, for gapless and critical cases, the SLD complexity diverges as $T^{-0.88}$ and $T^{-1}$ at zero temperature, implying that one requires a (qualitatively) polynomial number of successive orders $K$ to extract the total sensitivity.

From the above definition of $\mathcal{C}_\mathrm{SLD}$, an upper bound on the order $K$ for $L_\lambda^{(K)}$ to recover a certain fraction of QFI naturally arises as
\begin{equation}
    K\le \frac{\mathcal{C}_\mathrm{SLD}}{1-\frac{\mathcal{F}_K}{\mathcal{F}_Q}}-1=\frac{\mathcal{C}_\mathrm{SLD}}{\epsilon}-1,
\end{equation}
where $\epsilon$ is the fraction of information deficiency. However, an operationally desired benchmark is instead the minimum order that saturates a given fraction of total information, namely,
\begin{equation}
    K_\epsilon:=\mathrm{min}\Big\{K\Big|\frac{\mathcal{F}_K}{\mathcal{F}_Q}\ge 1-\epsilon\Big\},
\end{equation}
which pinpoints the minimum order at which $L_\lambda^{(K)}$ recovers at least $1-\epsilon$ of the QFI. The minimum order $K_{0.01}$ for recovery at $\epsilon=10^{-2}$ are depicted on top of $\mathcal{C}_\mathrm{SLD}$ using dashed lines. Notably, although the sufficient upper bound is approximately two orders of magnitude larger than the average order $\mathcal{C}_\mathrm{SLD}$, we typically only need $K_{0.01}$ to be one order of magnitude higher than $\mathcal{C}_\mathrm{SLD}$ in realistic operational setups.

\section{Discussion}
\label{sec:discussion} 

In summary, we have established the low-temperature classification of the equilibrium QFI across discrete, gapped-continuum, and gapless-continuum spectra. For a discrete spectrum, a parameter-dependent lowest excitation gap, $\partial_\lambda\Delta_1\neq0$, generically produces an initial enhanced sensitivity upon heating from zero temperature. For a gapped continuum, the leading correction takes the exponential cutoff $e^{-\beta\Delta_\mathrm{g}}$ multiplied by the leading algebraic contributions from population response, ground-state and thermally populated excited-state geometry. Consequently, the low-temperature QFI is enhanced if the coefficient of the dominant contribution is positive. In the gapless case, the exponential factor vanishes, and the QFI either remains finite, diverges logarithmically, or diverges algebraically as $T\to0$. At continuous quantum phase transitions, the low-energy scaling exponents can be related to the corresponding critical exponents and the scaling dimension of the parameter-induced perturbation. Taken together, the low-temperature enhanced sensitivity of thermal probes is determined by low-energy excitations rather than gap closing or criticality. Indeed, recent work~\cite{Mihailescu2026} has shown that a finite quantum-enhanced sensitivity arises even when the excitation gap increases. Our results extend this picture by demonstrating that the finite-temperature equilibrium QFI density can diverge with system size despite a finite excitation gap. We further elucidate our theory by analyzing several representative systems, including the semi-Dirac square lattice, the pseudospin-1 Rashba square lattice, and the long-range Kitaev chain. To complement the above results, our measurement analysis resolves the QFI across a hierarchy of operator orders and quantifies the complexity needed to access a given fraction of the total available information. Our results hence construct a systematic framework for assessing the finite-temperature sensing potential of equilibrium probes from their low-energy spectral and geometric properties.

A natural extension of this work is to move from equilibrium states to thermalization dynamics and study how metrological information builds up during the interaction with a finite-temperature reservoir. Nonequilibrium thermometry has shown that its QFI can develop transient maxima before equilibration, sometimes exceeding its equilibrium value~\cite{Mancino2017,Cavina2018,Yang2024,Ravell2024,Trombetti2026}. For Hamiltonian-parameter estimation, active driving can likewise enhance the QFI beyond its equilibrium value~\cite{Takanao2026}. An open question is when passive relaxation produces such an enhancement and how the population and eigenstate contributions determine its magnitude and timing. Another important direction concerns sensing near finite-temperature thermodynamic phase transitions, where thermal critical fluctuations rather than ground-state quantum fluctuations dominate the response. Thermodynamic criticality has already been shown to enhance parameter estimation at finite temperature in representative many-body models~\cite{hauke2016measuring,Wu2021}. Extending the present analysis to this regime could deepen our understanding of criticality-enhanced sensing by exploring beyond the conventional gap-closing picture of quantum critical sensing and clarifying how finite-temperature critical fluctuations enhance metrological sensitivity.

\section*{Data availability}
There are no publicly disclosed research data supporting this article. Further data and information are available upon reasonable request.

\section*{Code availability}
The code used to generate the numerical results presented in this study is available from the corresponding authors upon reasonable request.

\section*{Acknowledgements}
This work was supported by the National Research Foundation, Singapore under its Competitive Research Programme (CRP Award
No. NRF-CRP30-2023-0002) and
through the National Quantum Office, hosted in A*STAR,
under its Centre for Quantum Technologies Funding
Initiative (S24Q2d0009).

Any opinions, findings and conclusions or recommendations expressed in this material are those of the author(s) and do not reflect the views of the National Research Foundation,
Singapore.

\section*{Author contributions}
J.G. supervised the project. Z.Z. conceived the initial idea and provided additional supervision. X.H. and Z.Z. derived the analytical results. X.H. performed the numerical calculations. All authors contributed to discussions. X.H. wrote the first draft of the manuscript and J.G. guided substantial revision afterwards.  All authors contributed to the reviewing, editing, and proofreading of the manuscript and approved the final version.

\section*{Competing interests}
The authors declare no competing interests.

\bibliographystyle{naturemag-preprints}
\bibliography{reference}

\ifarXiv
    

\section*{Supplementary material}

# Supplementary Information for “Low-Temperature Quantum Metrology from Spectral and Geometric Structures”


Xingjian He,[1,2,*] Jiangbin Gong,[1,2,†] and Zhixing Zou[1,2,‡]

[1] *Department of Physics, National University of Singapore, Singapore 117551*
[2] *Centre for Quantum Technologies, National University of Singapore, Singapore 117543*


## I. INCOHERENT AND COHERENT DECOMPOSITION OF QFI

We consider a Hamiltonian $\hat{H}(\lambda) = \hat{H}_0 + \lambda \hat{H}_1$, where $\lambda$ is the parameter to be estimated and $\hat{H}_1 = \partial_\lambda \hat{H}$ is the driving term. We denote the eigenvalues and eigenstates of $\hat{H}(\lambda)$ by $E_n(\lambda)$ and $|n(\lambda)\rangle$, respectively. In what follows, we drop the explicit $\lambda$ dependence wherever no confusion arises.

The QFI can be expressed in terms of the symmetric logarithmic derivative (SLD) $\hat{L}_\lambda$, defined by

$$\partial_\lambda \hat{\rho}_\lambda = \frac{1}{2} \left( \hat{\rho}_\lambda \hat{L}_\lambda + \hat{L}_\lambda \hat{\rho}_\lambda \right), \tag{1}$$

as

$$\mathcal{F}_Q(\lambda) = \mathrm{Tr} \left( \hat{\rho}_\lambda \hat{L}_\lambda^2 \right). \tag{2}$$

Given the spectral decomposition of $\hat{\rho}_\lambda$ as $\hat{\rho}_\lambda = \sum_n p_n |n\rangle\langle n|$, the QFI can be equivalently expressed as

$$\mathcal{F}_Q = \sum_n p_n (\partial_\lambda \log p_n)^2 + 4 \sum_m p_m \sum_{n \neq m} \left( \frac{p_n - p_m}{p_n + p_m} |\langle n | \partial_\lambda m \rangle| \right)^2, \tag{3}$$

where terms with $p_n + p_m = 0$ are excluded from the second summation. This expression gives a natural decomposition

$$\mathcal{F}_Q = \mathcal{F}_{\mathrm{inc}} + \mathcal{F}_{\mathrm{coh}}, \tag{4}$$

where

$$\mathcal{F}_{\mathrm{inc}} = \sum_n p_n (\partial_\lambda \ln p_n)^2, \tag{5a}$$

$$\mathcal{F}_{\mathrm{coh}} = 4 \sum_m p_m \sum_{n \neq m} \left( \frac{p_n - p_m}{p_n + p_m} |\langle n | \partial_\lambda m \rangle| \right)^2. \tag{5b}$$

Under a variation of $\lambda$, both the eigenvalues $p_n$ and the eigenstates $|n\rangle$ may change,

$$\partial_\lambda \hat{\rho}_\lambda = \sum_n (\partial_\lambda p_n) |n\rangle \langle n| + \sum_n p_n \left( |\partial_\lambda n\rangle \langle n| + |n\rangle \langle \partial_\lambda n| \right). \tag{6}$$

These two changes are precisely what enter the two terms of the QFI in Eq. (5). The first contribution is determined by the squared change of the eigenvalues $\{p_n\}$, weighted by the Fisher information metric $p_n^{-1}$, whereas the second is determined by the squared change of the eigenstates $\{|n\rangle\}$. We therefore refer to the corresponding information as the incoherent contribution $\mathcal{F}_{\mathrm{inc}}$. It is precisely the classical Fisher information obtained by measuring the populations in the instantaneous eigenbasis. The second term originates from the rotation of the eigenbasis and generates off-diagonal components of $\partial_\lambda \hat{\rho}_\lambda$. It describes information encoded in the relative quantum structure of different eigenstates rather than in their populations, and we therefore refer to the associated contribution as the coherent part $\mathcal{F}_{\mathrm{coh}}$. Such information is absent from a population measurement and vanishes once the eigenbasis is independent of $\lambda$.


[*] xingjian.he@u.nus.edu
[†] phygj@nus.edu.sg
[‡] zouzx@nus.edu.sg

## II. INFRARED CONVERGENCE OF THE COHERENT QFI IN CONTINUOUS SPECTRA

We first consider the infrared convergence of the coherent contribution in a gapped continuum. The two exponents $\mu$ and $\sigma$ characterize different geometric channels and therefore need to be considered separately.

For the ground-to-continuum contribution, the standard nondegenerate perturbative identity for the eigenstates gives [1]

$$g_{0\eta} = |\langle\eta|\partial_\lambda 0\rangle|^2 = \frac{\left|\langle\eta|\partial_\lambda \hat{H}|0\rangle\right|^2}{\Delta(\eta)^2}. \tag{7}$$

Since $\Delta(\eta) \to \Delta_{\mathrm{g}} > 0$ as $\eta \to 0$, we have

$$g_{0\eta} \simeq \frac{\left|\langle\eta|\partial_\lambda \hat{H}|0\rangle\right|^2}{\Delta_{\mathrm{g}}^2}. \tag{8}$$

Thus, the finite gap itself does not guarantee an infrared singularity. If the matrix element is smooth at the continuum edge, $\left|\langle\eta|\partial_\lambda \hat{H}|0\rangle\right|^2 \sim \eta^r$ with $r \geq 0$, then $\mu = r \geq 0$, and therefore $\mu > -1$. A behavior $\mu \leq -1$ would require an additional threshold singularity in the matrix element or spectral measure, which is typically expected in a system with long-range interaction or local unbounded spectra.

The exponent $\sigma$ characterizes instead the geometric response of the thermally populated excited states. For two continuum states, the corresponding geometry element satisfies

$$g_{\eta\eta'} = \frac{\left|\langle\eta'|\partial_\lambda \hat{H}|\eta\rangle\right|^2}{[\Delta(\eta') - \Delta(\eta)]^2}. \tag{9}$$

Although the continuum is separated from the ground state by a finite gap, two excited states can become arbitrarily close in energy. Their contribution to the finite-temperature coherent response, however, is multiplied by the hyperbolic tangent thermal factor. For $\omega = \Delta(\eta') - \Delta(\eta) \to 0$, it becomes

$$\tanh^2\!\left(\frac{\beta\,[\Delta(\eta') - \Delta(\eta)]}{2}\right) g_{\eta\eta'} \simeq \frac{\beta^2}{4} \left|\langle\eta'|\partial_\lambda \hat{H}|\eta\rangle\right|^2, \tag{10}$$

so the apparent $1/\omega^2$ singularity is cancelled by the thermal filter. Therefore, for smooth excited-state matrix elements and a regular spectral measure, the excited-state geometric contribution is therefore infrared integrable, corresponding to $\sigma > -1$.

For the gapless continuum, the situation is qualitatively different because the excitation energy itself vanishes in the infrared. Eq. (7) now contains a vanishing denominator, $\Delta(\eta) \sim a\eta^\alpha$. If $\left|\langle\eta|\partial_\lambda \hat{H}|0\rangle\right|^2 \sim \eta^r$, then

$$g_{0\eta} \sim \eta^{r-2\alpha}, \tag{11}$$

so that $\mu = r - 2\alpha$. Hence, even if the matrix element itself is regular, the closing of the excitation gap can render the zero-temperature coherent QFI infrared divergent. Indeed, at $T = 0$ the low-energy contribution scales as $\int d\eta\, \eta^\mu$ and is convergent only for $\mu > -1$. At finite temperature, the ground-to-excited part of the coherent QFI takes the form $4 \int d\eta\, \eta^\mu \tanh^2\!\left(\frac{\beta a \eta^\alpha}{2}\right)$. Introducing $x = \beta a \eta^\alpha$ gives $\frac{4}{\alpha} (\beta a)^{-\frac{\mu+1}{\alpha}} \int dx\, x^{\frac{\mu+1}{\alpha}-1} \tanh^2\!\left(\frac{x}{2}\right)$. For $x \to 0$, $\tanh^2(x/2) \sim x^2/4$, so the integrand behaves as $x^{(\mu+1)/\alpha+1}$. The finite-temperature integral is therefore infrared convergent only when $\mu > -1 - 2\alpha$. For $\mu > -1$, the zero-temperature coherent QFI is infrared finite, corresponding to the regular regime discussed in the main text. At the marginal value $\mu = -1$, the finite-temperature integral behaves as $\int dx\, \tanh^2(x/2)/x$, which converges at the lower limit and grows logarithmically at the upper limit, yielding $\mathcal{Q}_{\mathrm{coh}}(T) \sim \ln \beta$. For $-1 - 2\alpha < \mu < -1$, the zero-temperature QFI is infrared divergent, while the finite-temperature integral remains convergent and gives $\mathcal{Q}_{\mathrm{coh}}(T) \sim \beta^{-(\mu+1)/\alpha}$. Since $\mu + 1 < 0$, this contribution diverges algebraically as $T \to 0$ but remains finite for any fixed $T > 0$. Finally, for $\mu \leq -1 - 2\alpha$, the finite-temperature integral itself is infrared divergent, and an infrared cutoff, such as a finite-size gap, is required.

For the excited-state geometric contribution, within the scaling form introduced in the main text, the thermal scaling function $\Phi_\sigma(x)$ is assumed to remain regular as $x \to 0$, so that the low-energy integral is convergent only for $\sigma > -1$. In contrast to $\mu$, the closing of the ground-state excitation gap does not by itself generate a singular $\sigma$. A singular behavior $\sigma \leq -1$ would require additional infrared criticality in the excited-state sector, such as a singular continuum threshold or an excited-state critical point approaching the low-energy edge. Such situations are not generated by the closing of the ground-state gap alone and lie beyond the regular continuum scaling considered here.

## III. RELATION BETWEEN $\mathcal{F}_K$ AND THE CLASSICAL FISHER INFORMATION $F_C[\hat{L}_{\lambda_0}^{(K)}]$

Based on the $K$th-order truncated construction in the main text, the exact SLD can be written as

$$\hat{L}_\lambda = \hat{L}_\lambda^{(K)} + \hat{R}_\lambda^{(K)}, \tag{12}$$

with $(\hat{L}_\lambda^{(K)}, \hat{R}_\lambda^{(K)})_\rho = 0$. Let $\hat{L}_\lambda^{(K)} = \sum_j l_j |j\rangle\langle j|$. For the projective measurement in this eigenbasis, the outcome probability is $\mathrm{Tr}[\hat{\rho}_\lambda |j\rangle\langle j|]$, and its derivative with respect to $\lambda$ is

$$\begin{aligned} \partial_\lambda \mathrm{Tr}[\hat{\rho}_\lambda |j\rangle\langle j|] &= \frac{1}{2}\mathrm{Tr}\Big[(\hat{\rho}_\lambda \hat{L}_\lambda + \hat{L}_\lambda \hat{\rho}_\lambda)|j\rangle\langle j|\Big] \\ &= l_j \,\mathrm{Tr}[\hat{\rho}_\lambda |j\rangle\langle j|] + (|j\rangle\langle j|, \hat{R}_\lambda^{(K)})_\rho. \end{aligned} \tag{13}$$

The corresponding classical Fisher information is therefore

$$\mathcal{F}_C[\hat{L}_\lambda^{(K)}] = \sum_j \frac{\Big(l_j \,\mathrm{Tr}[\hat{\rho}_\lambda |j\rangle\langle j|] + (|j\rangle\langle j|, \hat{R}_\lambda^{(K)})_\rho\Big)^2}{\mathrm{Tr}[\hat{\rho}_\lambda |j\rangle\langle j|]}. \tag{14}$$

Using the definition of $\mathcal{F}_K$, $\mathcal{F}_K = \mathrm{Tr}[\hat{\rho}_\lambda (\hat{L}_\lambda^{(K)})^2] = \sum_j l_j^2 \,\mathrm{Tr}[\hat{\rho}_\lambda |j\rangle\langle j|]$, and the orthogonality between the truncated SLD and the residual, $(\hat{L}_\lambda^{(K)}, \hat{R}_\lambda^{(K)})_\rho = \sum_j l_j (|j\rangle\langle j|, \hat{R}_\lambda^{(K)})_\rho = 0$, we obtain

$$\mathcal{F}_C[\hat{L}_\lambda^{(K)}] = \mathcal{F}_K + \sum_j \frac{(|j\rangle\langle j|, \hat{R}_\lambda^{(K)})_\rho^2}{\mathrm{Tr}[\hat{\rho} |j\rangle\langle j|]} \geq \mathcal{F}_K. \tag{15}$$

Hence, $\mathcal{F}_C[\hat{L}^{(K)}] = \mathcal{F}_K$ if and only if $(|j\rangle\langle j|, \hat{R}_\lambda^{(K)})_\rho = 0$ for every eigenstate of $\hat{L}_\lambda^{(K)}$.

## IV. EIGEN-DECOMPOSITION AND GEOMETRY MATRIX ELEMENT OF THE PSEUDOSPIN-1 MODEL

We consider the translationally invariant pseudospin-1 lattice Hamiltonian

$$\hat{H}(\lambda) = \sum_{\mathbf{k}} \hat{h}(\mathbf{k}, \lambda), \tag{16}$$

where the single-particle Bloch Hamiltonian is [2]

$$\hat{h}(\mathbf{k}, \lambda) = -2\sin k_y \hat{S}_x - 2\sin k_x \hat{S}_y - (\cos k_x + \cos k_y)\hat{S}_z^2 + \frac{\delta_T}{4}\hat{S}_z^2 + \frac{\lambda}{2}\hat{S}_z, \tag{17}$$

Here $\delta_T$ is the control parameter and $\lambda$ is the parameter to be estimated. We use the conventional spin-1 matrices in the $J_z$-basis $\{|{+1}\rangle, |0\rangle, |{-1}\rangle\}$:

$$\hat{S}_x = \frac{1}{\sqrt{2}}\begin{pmatrix} 0 & 1 & 0 \\ 1 & 0 & 1 \\ 0 & 1 & 0 \end{pmatrix}, \quad \hat{S}_y = \frac{1}{\sqrt{2}}\begin{pmatrix} 0 & -i & 0 \\ i & 0 & -i \\ 0 & i & 0 \end{pmatrix}, \quad \hat{S}_z = \begin{pmatrix} 1 & 0 & 0 \\ 0 & 0 & 0 \\ 0 & 0 & -1 \end{pmatrix}. \tag{18}$$

The perturbation is consequently

$$\hat{H}_1 = \partial_\lambda \hat{H} = \frac{1}{2}\sum_{\mathbf{k}} \hat{S}_z, \qquad \hat{h}_1 \equiv \partial_\lambda \hat{h} = \frac{1}{2}\hat{S}_z. \tag{19}$$

The eigenvalues, eigenstates, and geometric factors below are evaluated at $\lambda = 0$. They are exact throughout the Brillouin zone wherever the relevant bands are nondegenerate.

## A. Eigenvalues and eigenstates

Let

$$a_{\mathbf{k}} = \frac{\delta_T}{4}, \qquad r_{\mathbf{k}} = 2\sqrt{\sin^2 k_x + \sin^2 k_y}, \qquad r_{\mathbf{k}} e^{i\phi_{\mathbf{k}}} = -2\sin k_y - 2i \sin k_x. \tag{20}$$

For $r_{\mathbf{k}} > 0$, the full Bloch matrix becomes

$$\hat{h}(\mathbf{k}, \lambda) = \begin{pmatrix} a_{\mathbf{k}} + \lambda/2 & r_{\mathbf{k}} e^{-i\phi_{\mathbf{k}}}/\sqrt{2} & 0 \\ r_{\mathbf{k}} e^{i\phi_{\mathbf{k}}}/\sqrt{2} & 0 & r_{\mathbf{k}} e^{-i\phi_{\mathbf{k}}}/\sqrt{2} \\ 0 & r_{\mathbf{k}} e^{i\phi_{\mathbf{k}}}/\sqrt{2} & a_{\mathbf{k}} - \lambda/2 \end{pmatrix}. \tag{21}$$

To diagonalize the matrix, define the orthonormal states

$$|z\rangle = |0\rangle, \qquad |b_{\mathbf{k}}\rangle = \frac{e^{-i\phi_{\mathbf{k}}}|{+1}\rangle + e^{i\phi_{\mathbf{k}}}|{-1}\rangle}{\sqrt{2}}, \qquad |d_{\mathbf{k}}\rangle = \frac{e^{-i\phi_{\mathbf{k}}}|{+1}\rangle - e^{i\phi_{\mathbf{k}}}|{-1}\rangle}{\sqrt{2}}. \tag{22}$$

The transverse spin term couples $|z\rangle$ only to the bright state $|b_{\mathbf{k}}\rangle$, while the dark state $|d_{\mathbf{k}}\rangle$ is decoupled at $\lambda = 0$. Moreover, $\hat{S}_z |b_{\mathbf{k}}\rangle = |d_{\mathbf{k}}\rangle$ and $\hat{S}_z |d_{\mathbf{k}}\rangle = |b_{\mathbf{k}}\rangle$. Thus the single-particle block-Hamiltonian can be rewritten in the basis $\{|z\rangle, |b_{\mathbf{k}}\rangle, |d_{\mathbf{k}}\rangle\}$,

$$h(\mathbf{k}, \lambda) = \begin{pmatrix} 0 & r_{\mathbf{k}} & 0 \\ r_{\mathbf{k}} & a_{\mathbf{k}} & \lambda/2 \\ 0 & \lambda/2 & a_{\mathbf{k}} \end{pmatrix}. \tag{23}$$

Define

$$R_{\mathbf{k}} = \sqrt{a_{\mathbf{k}}^2 + 4r_{\mathbf{k}}^2}. \tag{24}$$

The eigenvalues corresponding to the three bands are

$$\epsilon_{\mathbf{k},-1} = \frac{a_{\mathbf{k}} - R_{\mathbf{k}}}{2}, \qquad \epsilon_{\mathbf{k},0} = a_{\mathbf{k}}, \qquad \epsilon_{\mathbf{k},+1} = \frac{a_{\mathbf{k}} + R_{\mathbf{k}}}{2}. \tag{25}$$

The adjacent gaps are

$$\Delta_{\mathbf{k},-1,0} = \epsilon_{\mathbf{k},0} - \epsilon_{\mathbf{k},-1} = \frac{R_{\mathbf{k}} + a_{\mathbf{k}}}{2}, \qquad \Delta_{\mathbf{k},0,+1} = \epsilon_{\mathbf{k},+1} - \epsilon_{\mathbf{k},0} = \frac{R_{\mathbf{k}} - a_{\mathbf{k}}}{2}. \tag{26}$$

Define the coefficients

$$s_{\mathbf{k}} = \sqrt{\frac{R_{\mathbf{k}} - a_{\mathbf{k}}}{2R_{\mathbf{k}}}} \qquad c_{\mathbf{k}} = \sqrt{\frac{R_{\mathbf{k}} + a_{\mathbf{k}}}{2R_{\mathbf{k}}}}, \tag{27}$$

we obtain the eigenstates in the original spin basis,

$$|u_{\mathbf{k},-1}\rangle = \begin{pmatrix} -s_{\mathbf{k}} e^{-i\phi_{\mathbf{k}}}/\sqrt{2} \\ c_{\mathbf{k}} \\ -s_{\mathbf{k}} e^{i\phi_{\mathbf{k}}}/\sqrt{2} \end{pmatrix}, \qquad |u_{\mathbf{k},0}\rangle = \begin{pmatrix} e^{-i\phi_{\mathbf{k}}}/\sqrt{2} \\ 0 \\ -e^{i\phi_{\mathbf{k}}}/\sqrt{2} \end{pmatrix}, \qquad |u_{\mathbf{k},+1}\rangle = \begin{pmatrix} c_{\mathbf{k}} e^{-i\phi_{\mathbf{k}}}/\sqrt{2} \\ s_{\mathbf{k}} \\ c_{\mathbf{k}} e^{i\phi_{\mathbf{k}}}/\sqrt{2} \end{pmatrix}. \tag{28}$$

## B. geometry matrix elements

For $m \neq n$, the quantum geometry element for estimation of $\lambda$ is $g_{mn}(\mathbf{k}) = \left|\langle u_{\mathbf{k},m} | \partial_\lambda u_{\mathbf{k},n} \rangle\right|^2$. Differentiating $\hat{h} |u_{\mathbf{k},n}\rangle = \epsilon_{\mathbf{k},n} |u_{\mathbf{k},n}\rangle$ and projecting onto $\langle u_{\mathbf{k},m}|$ gives

$$\langle u_{\mathbf{k},m} | \partial_\lambda u_{\mathbf{k},n} \rangle = \frac{\langle u_{\mathbf{k},m} | \partial_\lambda \hat{h} | u_{\mathbf{k},n} \rangle}{\epsilon_{\mathbf{k},n} - \epsilon_{\mathbf{k},m}}. \tag{29}$$

The derivative is taken for the full $\lambda$-dependent Hamiltonian before evaluating at $\lambda = 0$. In the bright–dark basis, $\partial_\lambda \hat{h}$ couples only $|b_{\mathbf{k}}\rangle$ and $|d_{\mathbf{k}}\rangle$ with matrix element $1/2$. Transforming to the ordered energy basis $\{|u_{\mathbf{k},-1}\rangle, |u_{\mathbf{k},0}\rangle, |u_{\mathbf{k},+1}\rangle\}$ gives

$$\partial_\lambda \hat{h} = \frac{1}{2} \begin{pmatrix} 0 & -s_{\mathbf{k}} & 0 \\ -s_{\mathbf{k}} & 0 & c_{\mathbf{k}} \\ 0 & c_{\mathbf{k}} & 0 \end{pmatrix}. \tag{30}$$

Consequently, the nonzero matrix elements are

$$\langle u_{\mathbf{k},-1}|\,\partial_\lambda \hat{h}\,|u_{\mathbf{k},0}\rangle = -\frac{s_{\mathbf{k}}}{2}, \qquad \langle u_{\mathbf{k},0}|\,\partial_\lambda \hat{h}\,|u_{\mathbf{k},+1}\rangle = \frac{c_{\mathbf{k}}}{2}. \tag{31}$$

Combining these matrix elements with Eq. (26) yields

$$g_{-1,0}(\mathbf{k}) = \frac{s_{\mathbf{k}}^2}{4\Delta_{\mathbf{k},-1,0}^2} = \frac{\sin^2 k_x + \sin^2 k_y}{(\epsilon_{\mathbf{k},+1} - \epsilon_{\mathbf{k},-1})(\epsilon_{\mathbf{k},0} - \epsilon_{\mathbf{k},-1})^3}, \qquad g_{0,+1}(\mathbf{k}) = \frac{c_{\mathbf{k}}^2}{4\Delta_{\mathbf{k},0,1}^2} = \frac{\sin^2 k_x + \sin^2 k_y}{(\epsilon_{\mathbf{k},+1} - \epsilon_{\mathbf{k},-1})(\epsilon_{\mathbf{k},+1} - \epsilon_{\mathbf{k},0})^3}. \tag{32}$$

The reverse channels satisfy $g_{0,-1} = g_{-1,0}$ and $g_{+1,0} = g_{0,+1}$, whereas $g_{-1,+1} = g_{+1,-1} = 0$. Thus these are the only two independent nonzero geometry matrix elements at $\lambda = 0$.

## C. Low-energy expansion and extraction of scaling exponents

To obtain the scaling exponents $(\alpha, \mu, \sigma)$ used in the main text, we expand the band energies and geometry matrix elements near the $\Gamma = (0, 0)$ point. In two spatial dimensions, the Brillouin-zone integration measure around $\Gamma$ is $d^2k/(2\pi)^2$. Introducing the continuum coordinate $\eta = k_x^2 + k_y^2 \sim k^2$ such that $d^2k \propto d\eta$, the expansions of the parameters in Eq. (20) and Eq. (24) for $\eta \ll 1$ take the form

$$\sin^2 k_x + \sin^2 k_y \simeq \eta \simeq 4 - \eta, \qquad a_{\mathbf{k}} \simeq a_0 + \frac{\eta}{2}, \qquad R_{\mathbf{k}} \simeq \sqrt{\left(a_0 + \frac{\eta}{2}\right)^2 + 16\eta}, \tag{33}$$

where $a_0 = (\delta_T - 8)/4$ controls the band gap at $\Gamma$. Note that the squared matrix elements are determined by the eigenstate weights $s_{\mathbf{k}}^2 = \Delta_{\mathbf{k},0,+1}/R_{\mathbf{k}}$ and $c_{\mathbf{k}}^2 = \Delta_{\mathbf{k},-1,0}/R_{\mathbf{k}}$. Consequently, the two independent geometry matrix elements in Eq. (32), which characterize the ground-to-middle channel $g_{-1,0}(\mathbf{k}) \sim \eta^\mu$ and the excited middle-to-upper channel $g_{0,+1}(\mathbf{k}) \sim \eta^\sigma$, reduce in the infrared limit to

$$g_{-1,0}(\mathbf{k}) \simeq \frac{\eta}{R_{\mathbf{k}}\Delta_{\mathbf{k},-1,0}^3}, \qquad g_{0,+1}(\mathbf{k}) \simeq \frac{\eta}{R_{\mathbf{k}}\Delta_{\mathbf{k},0,+1}^3}. \tag{34}$$

Depending on the value of $\delta_T$, we obtain three distinct scaling regimes:

### *1. Gapped continuum*

For $\delta_T > 8$, $a_0 > 0$ and $R_{\mathbf{k}} \simeq a_0 + \left(\frac{1}{2} + \frac{8}{a_0}\right)\eta$. From Eq. (26), the adjacent band gaps expand as

$$\Delta_{\mathbf{k},-1,0} = \frac{R_{\mathbf{k}} + a_{\mathbf{k}}}{2} \simeq a_0 + \left(\frac{1}{2} + \frac{4}{a_0}\right)\eta, \qquad \Delta_{\mathbf{k},0,+1} = \frac{R_{\mathbf{k}} - a_{\mathbf{k}}}{2} \simeq \frac{4}{a_0}\eta. \tag{35}$$

The ground band is separated from the middle band by a finite gap $\Delta_{\mathrm{g}} = a_0 > 0$ with a quadratic excitation edge ($\Delta_{\mathbf{k},-1,0} - \Delta_{\mathrm{g}} \sim k^2 \sim \eta$), while the upper two bands touch quadratically ($\Delta_{\mathbf{k},0,+1} \sim \eta$), corresponding to the dispersion exponent $\alpha = 1$. In terms of the eigenstates, $s_{\mathbf{k}}^2 \simeq (4/a_0^2)\eta$ vanishes linearly with $\eta$ whereas $c_{\mathbf{k}}^2 \to 1$. Substituting the gap expansions into Eq. (32) yields

$$g_{-1,0}(\mathbf{k}) \simeq \frac{\eta}{a_0^4}, \qquad g_{0,+1}(\mathbf{k}) \simeq \frac{\eta}{a_0(4\eta/a_0)^3} = \frac{a_0^2}{64}\eta^{-2}. \tag{36}$$

We thus extract $(\alpha, \mu, \sigma) = (1, 1, -2)$, which gives the low-temperature scaling exponents $\kappa_{\mathrm{gs}} = -(\mu + 1)/\alpha = -2$ and $\kappa_{\mathrm{ex}} = -(\sigma + 1)/\alpha = 1$.

### *2. Gapless continuum*

For $0 < \delta_T < 8$, $a_0 = -|a_0| < 0$ at $\Gamma$ (while the other high-symmetry points $M$ and $X, Y$ remain gapped with $a_M, a_{X,Y} > 0$). Expanding $R_{\mathbf{k}} \simeq |a_0| + \left(\frac{8}{|a_0|} - \frac{1}{2}\right)\eta$ in Eq. (26) reverses the two adjacent gaps:

$$\Delta_{\mathbf{k},-1,0} = \frac{R_{\mathbf{k}} + a_{\mathbf{k}}}{2} \simeq \frac{4}{|a_0|}\eta, \qquad \Delta_{\mathbf{k},0,+1} = \frac{R_{\mathbf{k}} - a_{\mathbf{k}}}{2} \simeq |a_0| + \left(\frac{4}{|a_0|} - \frac{1}{2}\right)\eta \sim \text{const.} \tag{37}$$

Here the lower band pair touches quadratically at $\Gamma$ ($\Delta_{\mathbf{k},-1,0} \sim k^2 \sim \eta$, giving $\alpha = 1$), while the upper band remains separated by $|a_0|$. Correspondingly, the eigenstate coefficients satisfy $s_{\mathbf{k}}^2 \to 1$ and $c_{\mathbf{k}}^2 \simeq (4/a_0^2)\eta$, which reverses the geometry scalings in Eq. (32):

$$g_{-1,0}(\mathbf{k}) \simeq \frac{\eta}{|a_0|(4\eta/|a_0|)^3} = \frac{|a_0|^2}{64}\eta^{-2}, \qquad g_{0,+1}(\mathbf{k}) \simeq \frac{\eta}{|a_0|^4} \sim \eta. \tag{38}$$

This yields $(\alpha, \mu, \sigma) = (1, -2, 1)$ and the low-temperature exponents $\kappa_{\mathrm{gs}} = -(\mu + 1)/\alpha = 1$ and $\kappa_{\mathrm{ex}} = -(\sigma + 1)/\alpha = -2$.

### 3. *Critical point*

At $\delta_T = 8$, all three bands meet at $\Gamma$. Since $a_{\mathbf{k}} \simeq \eta/2$ is subleading to $4r_{\mathbf{k}}^2 \simeq 16\eta$, we have $R_{\mathbf{k}} \simeq 4\eta^{1/2}$, and both adjacent gaps in Eq. (26) disperse linearly with momentum $k = \eta^{1/2}$:

$$\Delta_{\mathbf{k},-1,0} \simeq 2\eta^{1/2}, \qquad \Delta_{\mathbf{k},0,+1} \simeq 2\eta^{1/2}. \tag{39}$$

The eigenstate weights approach equal constants $s_{\mathbf{k}}^2 \to 1/2$ and $c_{\mathbf{k}}^2 \to 1/2$, and both geometry matrix elements scale inversely with $\eta$:

$$g_{-1,0}(\mathbf{k}) \simeq g_{0,+1}(\mathbf{k}) \simeq \frac{\eta}{(4\eta^{1/2})(2\eta^{1/2})^3} = \frac{1}{32}\eta^{-1}. \tag{40}$$

Hence $(\alpha, \mu, \sigma) = (1/2, -1, -1)$, placing the ground-to-middle channel at the marginal threshold $\mu = -1$.

---


\fi

\end{document}